\documentclass[letterpaper]{article} % DO NOT CHANGE THIS
\usepackage[draft]{aaai2026}  % DO NOT CHANGE THIS
\usepackage{times}  % DO NOT CHANGE THIS
\usepackage{helvet}  % DO NOT CHANGE THIS
\usepackage{courier}  % DO NOT CHANGE THIS
\usepackage[hyphens]{url}  % DO NOT CHANGE THIS
\usepackage{graphicx} % DO NOT CHANGE THIS
\usepackage{natbib}  % DO NOT CHANGE THIS AND DO NOT ADD ANY OPTIONS TO IT
\usepackage{caption} % DO NOT CHANGE THIS AND DO NOT ADD ANY OPTIONS TO IT
\usepackage{algorithm}
\usepackage{algorithmic}

\usepackage{newfloat}
\usepackage{listings}
\DeclareCaptionStyle{ruled}{labelfont=normalfont,labelsep=colon,strut=off} % DO NOT CHANGE THIS
\floatstyle{ruled}
\newfloat{listing}{tb}{lst}{}
\floatname{listing}{Listing}
\usepackage{amsmath}
\usepackage{booktabs}
\usepackage{multirow}
\usepackage{threeparttable}
\usepackage[justification=raggedright,singlelinecheck=false]{caption}

\title{Does Celebrity Political Endorsement Drive Political Participation? A Quasi-Experimental Study of Taylor Swift's 2024 Endorsement}
\author{
     Siyi Song\textsuperscript{\rm 1},
     Ashwin Rajadesingan\textsuperscript{\rm 1}
}
\affiliations{
     \textsuperscript{\rm 1}The University of Texas at Austin\\
     siyisong@utexas.edu\\
     arajades@austin.utexas.edu
}

\usepackage{bibentry}
\usepackage{xcolor}
\colorlet{olive}{black}
\newcommand{\answerYes}[1]{\textcolor{blue}{#1}}

\newcommand{\answerNA}[1]{\textcolor{gray}{#1}}

\begin{document}

\maketitle
\begin{center}
  \small Accepted for publication in the Proceedings of the
  International AAAI Conference on Web and Social Media (ICWSM 2027).
\end{center}
\begin{abstract}
Celebrity political endorsements (CPE) are increasingly common in modern politics, yet causal evidence of their effect on political engagement remains limited. In this study, we evaluate the mobilization effect of Taylor Swift's endorsement of the Democratic presidential candidate, Kamala Harris, during the 2024 presidential election. Using a difference-in-differences design with Reddit data, we match Taylor Swift fans (treatment group) with two groups of control users and compare their political commenting activity before and after the endorsement. At the aggregate level, results were sensitive to the choice of control group: after the endorsement, Swift fans showed no significant change in political engagement relative to r/Music control users, but showed a significant increase relative to other celebrity fan control users. When examined by ideology, the endorsement mobilized both left-leaning and right-leaning fans. The direction of mobilization largely followed fans' pre-existing ideologies: left-leaning fans engaged more in left-leaning communities, while right-leaning fans engaged more in right-leaning communities. Fans without known political ideology, notably, were mobilized into left-leaning communities, signaling potential new engagement in the endorser's political camp. Moreover, mobilization was stronger among fans who were deeply involved in fan communities. These findings provide causal evidence for the impact of CPE.

\end{abstract}

% Uncomment the following to link to your code, datasets, an extended version or similar.
% You must keep this block between (not within) the abstract and the main body of the paper.
% \begin{links}
%     \link{Code}{https://aaai.org/example/code}
%     \link{Datasets}{https://aaai.org/example/datasets}
%     \link{Extended version}{https://aaai.org/example/extended-version}
% \end{links}

\section{Introduction}

As celebrities increasingly step into the political arena, their endorsements of political candidates, campaigns, and issues have become a recurring feature of modern elections. This phenomenon, known as celebrity political endorsement (CPE), refers to the use of celebrity popularity to promote political causes \cite{friedrich2019celebrity}. Because celebrities often function as role models and command public attention, CPE can reach audiences that conventional political communication often fails to engage. As \citeauthor{mcdevitt1998second} \shortcite{mcdevitt1998second} argue, mobilizing citizens requires reaching them in the spaces they already inhabit, such as music, entertainment, and social media. Celebrities are precisely active in these cultural spaces where people routinely spend their time. As a result, CPE may translate cultural engagement into political participation in ways that traditional campaigns cannot.

Despite this potential, scholarly evidence for CPE’s effectiveness is mixed. Some studies find meaningful mobilization effects on voting intention or voting turnout \cite{chou2015celebrity, garthwaite2013can}, while others find no impact at all \cite{friedrich2019celebrity}. A key challenge across this literature is establishing a causal relationship between CPE and political mobilization. Endorsements often coincide with other campaign events, making it difficult to isolate the effect of these concurrent events. Without a control group and a temporal design, most existing evidence remains correlational. Whether CPE produces a causal effect on political mobilization, and which individuals it mobilizes, remains largely unresolved.

We address these gaps by examining Taylor Swift's endorsement of the Democratic presidential candidate Kamala Harris on September 10, 2024. We treat this endorsement as a quasi-experiment and employ a difference-in-differences design using Reddit data. We match Swift fans (treatment group) with two control groups: users from r/Music and users from other celebrity fan communities, yielding 262,851 users in total. We measure the mobilization effect of the endorsement using political commenting on Reddit, defined as users’ commenting activity in political communities. Political commenting, as a form of everyday online political engagement, requires deliberate effort \cite{wang2022liking} and has been shown to serve as a gateway to offline political participation \cite{gil2014social}. The following are our key findings:
\begin{enumerate}
    \item At the aggregate level, the mobilization effect was sensitive to the choice of control group. After the endorsement, relative to r/Music control users, Swift fans did not significantly change their political engagement. However, relative to celebrity fan control users, Swift fans significantly increased political engagement by 12.5\%.
    \item Examining by ideology reveals a consistent pattern: both left- and right-leaning Swift fans significantly increased their political engagement following the endorsement relative to control users with the same ideology. This cross-ideological mobilization suggests that attachment to the celebrity, rather than agreement with her political stance, was the primary driver of engagement.
    \item The direction of the mobilization varied by fans’ political ideologies. Left-leaning Swift fans increased their political engagement in left-leaning political communities, whereas right-leaning Swift fans increased their political engagement in right-leaning political communities. These findings suggest that the direction of mobilization largely followed fans’ pre-existing political ideologies. Endorsement appears to mobilize rather than convert ideologically opposing fans.
    \item Swift fans without known ideology increased their political engagement in left-leaning political communities, signaling potential new engagement attracted by the endorsement in the endorser’s political camp. 
    \item Mobilization effect increased with fan involvement. Swift fans who were more actively involved in fan communities showed a larger increase in political engagement after the endorsement. 
    \item Mobilization effect did not change with political involvement in a fan-specific way. Both fans and control users with high political involvement showed smaller increases in political engagement, indicating a general ceiling effect rather than a CPE-specific effect.

\end{enumerate}

\section{Related Work}
\subsection{Celebrity Political Endorsement (CPE) and Political Mobilization}

Research suggests that celebrities accumulate capital and symbolic power in their professional fields, which grants them the ability to command public attention \cite{driessens2013celebrity}. When celebrities engage in political endorsement, they transfer this capital and legitimacy into the political realm \cite{chen2024metoo}. Numerous empirical studies demonstrate that CPE can successfully mobilize citizens. \citeauthor{austin2008celebrity} \shortcite{austin2008celebrity} examined celebrity-led get-out-the-vote campaigns in the United States and found that such campaigns increased young voters’ situational involvement and self-efficacy. \citeauthor{chou2015celebrity} \shortcite{chou2015celebrity} showed that endorsements by entertainment idols can significantly increase turnout intentions among young voters in Taiwan. \citeauthor{garthwaite2013can} \shortcite{garthwaite2013can} estimated that Oprah Winfrey’s endorsement of Barack Obama in 2008 generated approximately one million additional votes, along with significant increases in overall voter turnout.

Despite these successes, CPE still has constraints that limit its mobilization effects. As \citeauthor{driessens2013celebritization} \shortcite{driessens2013celebritization} notes, possessing a fan base in the entertainment field is insufficient for celebrities to build up the same level of legitimacy in the political field. Some empirical studies find that CPE has no mobilizing effect at all. A national survey \cite{pew2007oprah} found that most respondents reported that a celebrity could not influence their political behavior. A large-scale experiment across five European countries found no conclusive evidence that endorsements by well-known musicians increased voting intentions, suggesting that citizens often hold strong reservations about relying on celebrities for political guidance \cite{friedrich2019celebrity}. 

Overall, existing findings on the mobilization effects of CPE remain mixed. To clarify this issue, we ask:

\textit{\textbf{RQ1:} How does Taylor Swift's political endorsement change political engagement among her fans? }

We use observational Reddit data to track political commenting behavior and measure mobilization effects. Political commenting is a form of everyday online political engagement that requires more deliberate effort than passive actions like liking or sharing \cite{wang2022liking}. It is best understood as a form of expressive participation, in which individuals publicly articulate political views and engage in discussion \cite{gibson2013conceptualizing}. Prior research suggests that expressing political opinions publicly can strengthen attitudes, increase issue knowledge, and encourage subsequent political engagement \cite{pingree2007messages}. Additionally, research also indicates that online commenting can serve as a gateway to offline political participation \cite{gil2014social}.

Our study addresses several limitations of prior research on CPE. First, we employ a difference-in-differences design with a treatment group (i.e., Swift fans) and two matched control groups, which allows us to estimate causal effects while controlling for concurrent political events that affect all users. Second, unlike self-reported data commonly used in prior studies, which are vulnerable to social desirability bias as respondents are typically reluctant to admit that a celebrity influenced their political behavior \cite{wood2007political}, social media behavior captures revealed rather than stated political engagement. Additionally, our approach measures actual political behavior instead of behavioral intentions, providing stronger evidence of real-world influence. Finally, we move beyond estimating a single aggregate mobilization effect to examine who is mobilized and where that mobilization is directed, providing a more granular account of CPE's effects than prior studies. 

\subsection{Moderators of the Effect of CPE}
\subsubsection{Political Ideology} The effectiveness of political endorsement is likely dependent on the recipient’s pre-existing political ideologies. People find political endorsements from ideologically aligned sources to be more persuasive \cite{nicholson2012polarizing}, since they inherently strive to maintain cognitive consistency \cite{van2018partisan}. Research shows that when a celebrity endorses a political candidate, the effect is typically strongest among individuals who are already ideologically aligned with that candidate \cite{chou2015celebrity}. Conversely, when a celebrity endorses a candidate that conflicts with the voter’s ideology, the perceived social distance increases, causing the voter to distance themselves from the message \cite{chou2015celebrity}. However, this phenomenon is not always observed. In a controlled experiment testing the impact of Winfrey’s endorsement of Obama, the effect on participants’ voting intentions did not vary based on their party identification \cite{pease2008oprah}, suggesting that even though voters disagree with the endorser’s political stance, they are still mobilized to participate. This case indicates that attachment to a celebrity may override the ideological barrier. Because Taylor Swift endorsed a Democratic candidate, it remains unclear whether her endorsement would primarily mobilize ideologically aligned (left-leaning) fans or extend across the ideological spectrum. Therefore, we ask:

\textit{\textbf{RQ2a:} How does Taylor Swift's endorsement mobilize Swift fans with different political ideologies?}

Prior work demonstrates that when celebrities show a political stance in an endorsement, it drives people toward specific political candidates or causes \cite{chou2015celebrity,garthwaite2013can}. That is, mobilization is not simply a matter of increased political participation, but of \textit{directional} participation. This pattern may also exist in online engagement. Online political communities are not ideologically uniform. Reddit, for instance, is organized into subreddits that vary in their political orientation (i.e., left-leaning, centrist, and right-leaning subreddits). If celebrity endorsements mobilize political engagement, that engagement is unlikely to be distributed evenly across subreddits with different political orientations. Instead, fans may concentrate their activated political energy in spaces where they anticipate agreement and validation \cite{bond2022political}.

Importantly, this directional mobilization may not be uniform across fans with different political ideologies. As noted above, endorsements tend to be most persuasive among ideologically aligned recipients. A Swift fan whose political views align with the endorsed candidate may be mobilized toward left-leaning communities. \textcolor{olive}{However, for fans whose political views are misaligned, they might either be swayed toward left-leaning spaces or experience psychological reactance, a motivational state aimed at restoring autonomy \cite{brehm1966theory}. Reactance is especially likely to occur when individuals' beliefs contradict a persuasive message \cite{ma2019psychological}. As the endorsement contradicts the political beliefs of right-leaning fans, they may perceive it as an attempt to influence their views, thereby triggering reactance. As a result, rather than being persuaded, these fans may respond by reasserting their identity more forcefully \cite{brehm1966theory}. One such behavior could be retreating to ideologically congruent spaces where the endorsement is contested or criticized. Therefore, we further examine:}
 
\textit{\textbf{RQ2b:} How does the direction of mobilization (i.e., the type of political community where fans engage) vary across Swift fans with different political ideologies?}

\subsubsection{Fan Involvement}The effectiveness of CPE also depends on the audience's level of involvement with the celebrity. Unlike political ads or news coverage, which reach broad populations, celebrity endorsements primarily target those who already follow the celebrity. Brown et al. \shortcite{brown2003social} argue that celebrities can only induce behavioral change when recipients maintain at least a minimal level of involvement with the celebrity. This involvement is rooted in parasocial relationships, which generate one-sided feelings of closeness that make recipients more susceptible to the endorsement's influence \cite{brown2015examining}. Such attachment also gives rise to fan communities, where members form affective ties and collective identities \cite{van2004imagining}. Involvement with the celebrity, therefore, operates both at the individual level through parasocial attachment and at the group level through fandom. Fans who are more deeply involved in fan communities tend to have stronger parasocial ties and identify more closely with the celebrity, making the endorsement feel more personally relevant. We therefore expect that: 

\textit{\textbf{H1:} Following the endorsement, Swift fans with higher levels of fan involvement show a greater increase in political engagement than fans with lower fan involvement.}

\subsubsection{Political Involvement}
The effectiveness of CPE also depends on the recipients' prior political involvement. The Elaboration Likelihood Model \cite{cacioppo1986central} offers an explanation. Politically involved and knowledgeable recipients process political messages via the central route. They usually evaluate substantive issue content and treat a celebrity endorser as an irrelevant peripheral cue. Less politically involved recipients, lacking the cognitive frameworks for central processing, rely on the peripheral route, where celebrities' fame and likability serve as persuasive shortcuts. Therefore, we expect that politically disengaged individuals are more likely to be mobilized by CPE than politically engaged individuals \cite{austin2008celebrity, veer2010if}. We propose:

\textit{\textbf{H2:} Following the endorsement, Swift fans with lower levels of political involvement show a greater increase in political engagement than fans with higher political involvement.}

\subsection{Why Taylor Swift?}
Not all celebrities are equally positioned to influence political behavior. Jackson et al. \shortcite{jackson2025taylor} distinguish between ordinary celebrities and “super-celebrities”, such as Taylor Swift, whose endorsement potential is amplified by both the sheer size of their audience and the depth of fans’ attachment to them \cite{driessen2022campaign}. By 2024, Swift had become one of the most commercially dominant artists in the world, with hundreds of millions of social media followers and a devoted fan community \cite{variety2024spotify}. Scholars argue that celebrities at the height of their popularity who choose to engage in politics are particularly worthy of scholarly attention \cite{jackson2025taylor}. Swift’s 2024 political endorsement is precisely such a moment. When Swift endorsed Kamala Harris on September 10, 2024, over 400,000 people visited vote.gov within 24 hours, roughly 13 times the site’s typical daily traffic \cite{cbsnews2024swift}.

Given her scale of influence, Swift’s 2024 endorsement represents a very likely case for detecting the effects of CPE. If her endorsement cannot mobilize political participation, it seems less likely that other celebrity endorsements would do so either. If it does matter, then evidence of its influence would provide a useful benchmark for evaluating the effects of CPE more broadly.

\section{Data and Methods}

\subsection{Reddit Data}
We use data from both the Pushshift and Arctic Shift datasets
 \cite{baumgartner2020pushshift, heitmann2024arcticshift}. Reddit is organized into topic-based communities, which makes it straightforward to identify Taylor Swift fan communities, other comparable communities (to identify control users), and political communities (to measure political mobilization). The Institutional Review Board (IRB) determined that this study did not constitute human subjects research.

\subsection{Study Event}
On September 10, 2024, Taylor Swift published an Instagram post endorsing Kamala Harris and encouraging her followers to make their own decisions and vote \cite{swift2024endorsement}. We use this event as a natural quasi-experiment. Taylor Swift fans are the treatment group exposed to the endorsement. The timing of the endorsement was outside the control of individuals and unrelated to their prior political activity, making it an exogenous event. We collect data on political commenting in the 60 days before and after September 10, 2024, yielding a 121-day observation window. We compare Swift fans and two groups of control users using a difference-in-differences (DiD) approach to estimate causal inferences, described in the following sections.

\subsection{Identifying Swift Fan Group}
We define Swift fans as users who received positive feedback from r/TaylorSwift (300,000 weekly users, as of 2026) or r/Swifties (18,000 weekly users, as of 2026), the two largest Taylor Swift fan communities on the platform. To operationalize this, we measure each user's average comment score in the two fan communities and retain users with a score greater than 1 during the 12 months preceding the endorsement (September 9, 2023, to September 9, 2024). A comment score above 1 indicates that a user's comments received net upvotes from the community (default comment score is 1), suggesting approval within the fan group. This process can filter out most casual contributors and potential anti-fans. After removing known bots and moderators, this yields 87,617 users as our treatment group.

\subsection{Identifying Control Groups}
We construct two control groups and match them separately with Swift fans. This allows us to estimate the mobilization effect relative to each control group and to test whether findings are robust to the choice of control group. 

\subsubsection{r/Music control group} The first control group consists of users from r/Music. We select this subreddit because (1) its users share an interest in popular music but lack parasocial attachment to Swift specifically, and (2) it is a large and active subreddit with approximately 2,600,000 weekly visitors as of 2026, providing enough users with matching characteristics.
We select users who commented in r/Music during the 12 months preceding the endorsement but had no commenting activity in r/TaylorSwift or r/Swifties over the same period. \textcolor{olive}{This ensures that users in the control group do not overlap with Swift fans.}

This control group represents users with a general interest in music but may not be fans of a particular artist. To address this, we construct another control group, described below.
\subsubsection{Celebrity fan control group} The second control group consists of users from three large celebrity fan communities: Ariana Grande (r/ariheads), Eminem (r/Eminem), and BTS (r/bangtan). These users are fans of other celebrities, making them a closer comparison to Taylor Swift fans. We pool users from these communities because, although these are already relatively large celebrity subreddits, they are still substantially smaller than Taylor Swift’s fan communities on Reddit, and no single community alone provides a sufficient pool of matched control users. We apply the same criterion, selecting users who commented in one of these communities during the 12 months preceding the endorsement but had no comments in r/TaylorSwift or r/Swifties. \textcolor{olive}{This ensures that users in the control group do not overlap with Swift fans.}

Ariana Grande and Eminem also endorsed Kamala Harris in late October 2024, about six weeks after Swift's endorsement. Because their endorsements came later, the comparison can still capture Swift's mobilization effect. If anything, any mobilization they produced among their own fans would attenuate rather than inflate our estimate, making this a conservative test. BTS did not endorse any candidate.

\textcolor{olive}{The two control groups are designed to address different sources of confounding. The r/Music group controls for general interest in music and exposure to entertainment-related discussion, whereas the celebrity fan group additionally controls for participation in celebrity-centered communities, parasocial attachment, and fandom identity. Both control groups are subject to the same external influences from the broader election environment as the treatment group. They thus provide two plausible counterfactuals for Swift fans. The matching procedure below further improves group comparability, strengthening the plausibility that they would respond similarly to other concurrent events and follow similar trajectories in the absence of the endorsement.}

\subsubsection{Matching procedure} Similar to a traditional experiment, we match treated users with control users who have comparable characteristics. The goal of the matching process is to control for underlying confounding factors, ensuring that differences in post-endorsement behavior are not due to differing baseline characteristics between the groups. We match Swift fans separately with each control group. For each control group, we identify the nearest control user for each Swift fan in a multivariate covariate space using Mahalanobis Distance Matching (MDM), following \citeauthor{chandrasekharan2017you} \shortcite{chandrasekharan2017you}. We match on four covariates:

\textbf{Account Age: }the number of days elapsed between a user’s first-ever comment on Reddit and the endorsement date (September 10, 2024). This measures how long a user has been an active Reddit participant and serves as a proxy for platform tenure.

\textbf{Community Karma: }the sum of scores on all comments made by the user during the 12 months preceding the endorsement in their respective community subreddit. This captures community-specific reputation.

\textbf{Fan Involvement: }the total number of comments made by the user during the 12 months preceding the endorsement in their respective community subreddit. This captures each user's overall engagement level in their community. This variable is also a moderator used to evaluate H1. We log-transform the measure when examining the hypothesis to account for skewness.

\textbf{Political Involvement: }the total number of comments made by the user during the 12 months preceding the endorsement across all known political subreddits identified by Rajadesingan et al. \shortcite{rajadesingan2021political}. This captures each user’s political activity before the endorsement. This variable is also a moderator used to evaluate H2. We log-transform the measure to account for skewness.

Matching is performed without replacement at a 1:1 ratio, yielding 87,617 matched pairs for each control group, that is, 87,617 Swift fan–r/Music pairs and 87,617 Swift fan–celebrity fan pairs. After matching, for the r/Music control group, the standardized mean differences (SMD) between fans and control users on the four matching variables are all within the conventionally acceptable range (
$|\text{SMD}| < 0.25$; \citealt{stuart2010matching}). For the celebrity fan control group, one matching variable exceeds the acceptable threshold: the SMD for \textit{Fan Involvement} is 0.29, slightly above the conventional 0.25. This reflects the difficulty of finding celebrity fans who are as active and involved in their communities as Swift fans. We address this by including a user-level fixed effect in all regression models. The fixed effect absorbs stable individual differences in baseline activity, so any remaining imbalance in pre-endorsement is unlikely to bias the estimated treatment effect.

\subsection{Assessing User and Subreddit Ideology}
To examine RQ2a and RQ2b, we estimate the political ideologies of Reddit users and subreddits. Since users do not explicitly state their ideologies on Reddit, we infer them from their participation behavior.

Our approach, similar to \citeauthor{barbera2015tweeting} \shortcite{barbera2015tweeting}, \citeauthor{bond2022political} \shortcite{bond2022political}, relies on the assumption of political homophily: users comment more often and receive more positive feedback in communities that align with their own political views. We represent each user's Reddit activity as a matrix $A$, where $A_{ij}$ is the number of comments with positive scores posted by user \textit{i} in political subreddit \textit{j}. We apply correspondence analysis to this matrix to identify the latent political ideology \cite{greenacre2017correspondence}. \textcolor{olive}{Correspondence analysis is a dimensionality reduction technique. Following \citeauthor{barbera2015tweeting} \shortcite{barbera2015tweeting}, first, we standardize the matrix A using its column and row sums. This accounts for differences in users’ overall commenting activity and subreddits’ overall popularity. Second, we apply singular-value decomposition to the standardized matrix to identify a plane that most closely represents the data. Finally, we project users and subreddits onto this plane. Users with similar commenting patterns and subreddits with similar user bases lie close together. Given our homophily assumption and the restriction to political subreddits, the resulting projections of the users and subreddits are on a latent ideology axis such that more left-leaning users or subreddits are at one end and right-leaning users or subreddits are at the other.}

We estimate ideology using comments on known political subreddits identified by Rajadesingan et al. \shortcite{rajadesingan2021political}. Comments used were posted between January 1, 2015, and September 9, 2024, the day before the endorsement, making sure post-endorsement political engagement does not contaminate the pre-existing ideology estimate before the endorsement. We restrict to users with at least 10 comments with a score more than 1 across at least 2 political communities. Following \citeauthor{barbera2015tweeting} \shortcite{barbera2015tweeting}, we first identify the ideological latent space using a group of the most politically active users, those who have comments with a score of more than 1 in at least 10 communities, whose activities in political subreddits are expected to be especially homophilic. This allows for robust estimation of the ideological positions of the subreddits. We then project all remaining users onto the same ideological space. The coordinates for these users correspond to their ideological positions. We standardize these values for easy interpretation.

\begin{figure} [H]
  \centering
  \includegraphics[width=\columnwidth]{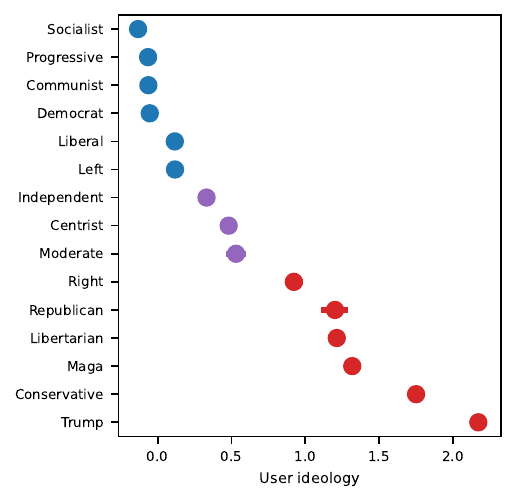}
  \caption{Validation of the user ideology measure. Points show mean
           estimated ideology scores for users with a flair, with 95\% CIs. Blue = left-leaning; purple = centrist; red = right-leaning.}
  \label{fig:ideo_validation}
\end{figure}

Similar to \citeauthor{bond2022political} \shortcite{bond2022political}, we validate the estimated ideology using self-assigned user flairs in political subreddits. Users use flairs such as ``Conservative'' or ``Progressive'' to indicate their ideology. We identify commonly used terms to describe political ideology and identify users with flairs containing one of those terms. Figure~\ref{fig:ideo_validation} shows the average estimated ideology of those users having a flair containing these terms. Consistent with our expectation, users with left-leaning flairs (e.g., Socialist, Progressive, Communist) score further left, users with centrist flairs (e.g., Independent, Centrist) fall in the middle, and users with more right-leaning flairs (e.g., Maga, Conservative, Trump) score further right, supporting the validity of the estimates.

\begin{figure}[H]
  \centering
  \includegraphics[width=\columnwidth]{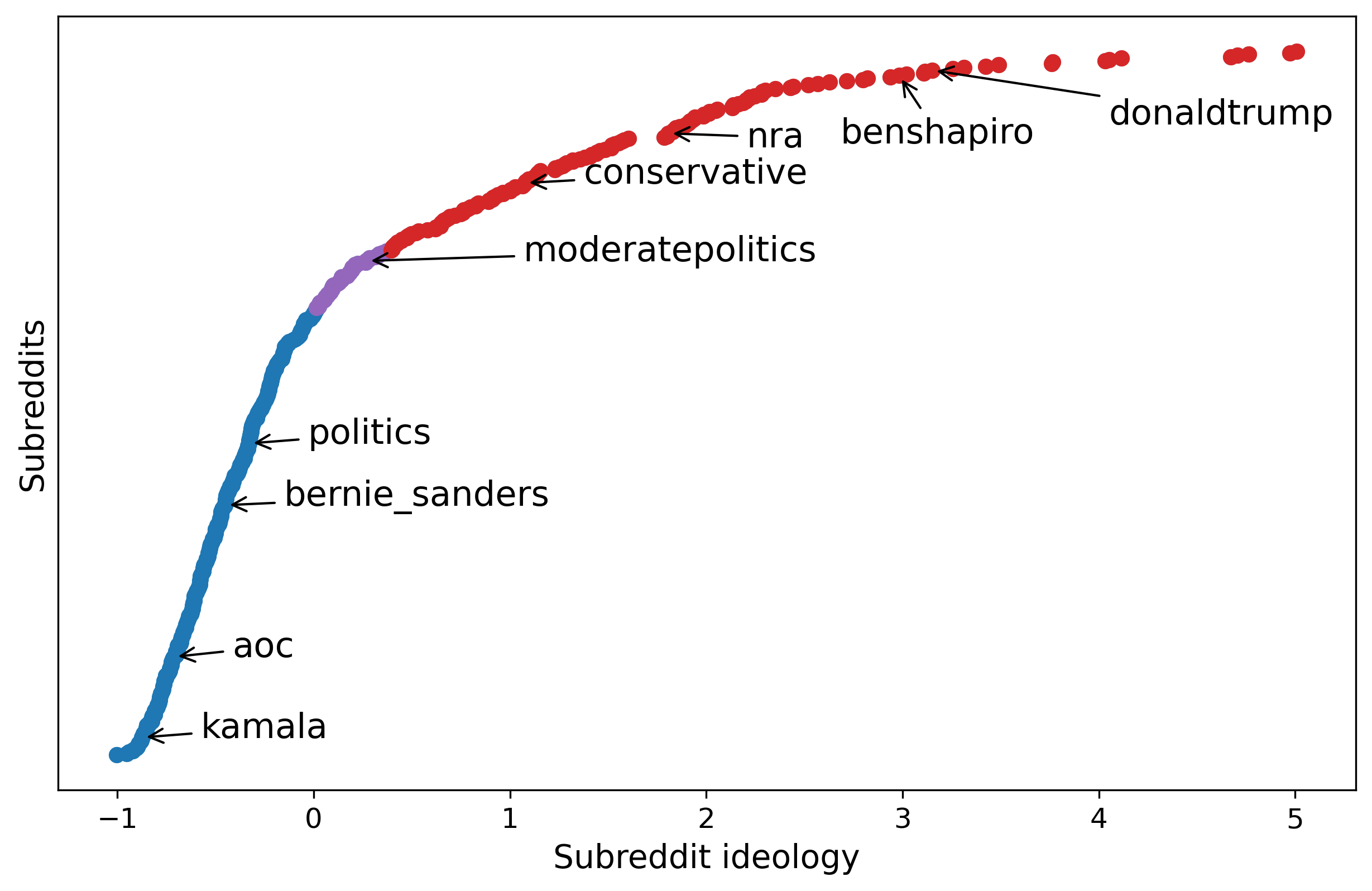}
  \caption{Validation of the subreddit ideology measure. Points show ideology scores for subreddits. Labels show examples of subreddits with recognizable partisan leanings. Blue = left-leaning; purple = centrist; red = right-leaning.}
  \label{subreddit_validation.png}
\end{figure}

To validate the estimated ideology of subreddits, we examine where well-known partisan subreddits fall on the estimated scale. Subreddits with recognizable left- or right-leaning should land on the left or right side of the scale, respectively. Figure~\ref{subreddit_validation.png} shows the validation of the subreddits' ideology scores. Consistent with expectations, left-leaning subreddits like r/kamala and r/aoc fall at the left end of the scale, centrist subreddits like r/moderatepolitics sit near the center, and right-leaning subreddits like r/benshapiro and r/donaldtrump fall at the right end, indicating that the estimated scores correctly place subreddits along the ideological spectrum.

\textcolor{olive}{We classify users with a score below 0 as left-leaning, above 0.4 as right-leaning, and between 0 and 0.4 as centrist. We select 0 and 0.4 as cut points because they yield the highest accuracy, 80.38\%, when validated against user flair data from 64,823 unique users. This produces 1,848,150 left-leaning, 586,700 right-leaning, and 206,630 centrist users in total. We report the cut points selection procedure, sensitivity checks, and per-class classification performance in Appendix A. We apply the same cut points to classify subreddits, yielding 328 left-leaning, 148 right-leaning, and 49 centrist subreddits.}

Since the ideology measure requires a certain amount of prior activity in political subreddits, only 14\% of Swift fans have an ideology estimate. We label fans without an estimated ideology as \textit{fans without known ideology}, which is the majority of the fan group. This group is also overall less politically active compared with fans with ideology estimates. We include the ideology distribution for Swift fans and control groups in Appendix B. 

\textcolor{olive}{We note that the ideology estimation uses about nine years of Reddit activity (January 1, 2015 to September 9, 2024). Since this is a long window, users' ideology could shift. We therefore re-estimate ideology using the same procedure on comments from a shorter, more recent window (January 1, 2020 to September 9, 2024) and redo the analysis. The results remain consistent. We include details in Appendix C. Overall, the comparison indicates that the estimated ideology remains stable when using a shorter estimation window.
}

\subsection{Outcome Variables}
\subsubsection{Political commenting} This is the number of comments each user posted per day across all political subreddits. We collect this for both Swift fans and control users over the 60 days before and after September 10, 2024 (the endorsement day), yielding a 121-day observation window.

\subsubsection{Political commenting by subreddit ideology} To examine the direction of mobilization (RQ2b), we count the number of comments each user posted per day in left-leaning, centrist, and right-leaning political subreddits separately. 
\textcolor{olive}{
\subsection{Assumption Checks}}
\textcolor{olive}{
The DiD design relies on three key assumptions: parallel trends, no anticipation, and the Stable Unit Treatment Value Assumption (SUTVA). We assess each assumption before conducting the main analyses.}

\begin{figure}[H]
  \centering
  \includegraphics[width=\columnwidth]{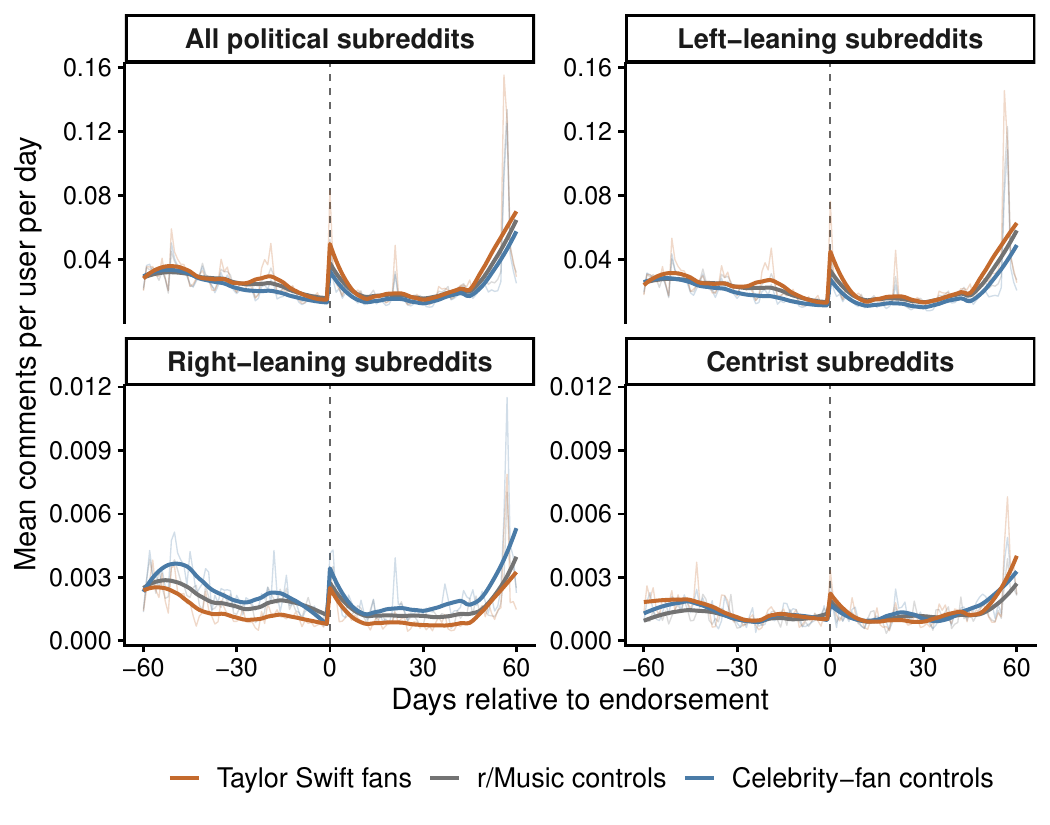}
  \caption{Daily comments per user across the four outcomes. Thin lines show raw daily means. Thick lines show LOESS-smoothed trajectories. The dashed vertical line represents endorsement day.}
  \label{fig:parallel-trends}
\end{figure}

\textcolor{olive}{The parallel-trends assumption requires that, in the absence of the endorsement, political commenting among Taylor Swift fans and control users would have changed similarly over time. We assess this assumption using both graphical and regression-based diagnostics \cite{ryan2015we,wing2018designing}. For each group, we plot the mean number of political comments per user per day across the 121-day study window. We construct separate time-series plots for four outcomes: the total number of comments across all political subreddits and the numbers of comments in left-leaning, right-leaning, and centrist political subreddits. The pre-endorsement portions of the plots provide the diagnostic for parallel trends, and the post-endorsement portions show the timing and dynamics of any subsequent divergence.}
\textcolor{olive}{
Across all four outcomes, Swift fans and both control groups follow broadly similar trajectories before the endorsement, with no systematic divergence (Figure~\ref{fig:parallel-trends})\footnote{Several concurrent events are visible in the time series. The endorsement occurred on the same day as the first presidential debate, and the control groups also exhibited a surge in political engagement on that day. Election Day fell on day $+56$ (November 5), and both the treatment and control groups showed another surge. Because treatment and control groups were all subject to these external influences, our DiD models isolate the treatment effect by differencing out the shared impact of these concurrent events.}. We also conduct formal regression tests for the four outcomes. We include details in Appendix D. The results show no evidence of differential linear pre-trends for any outcome or either control-group comparison, consistent with the visual evidence. These diagnostics support the parallel-trends assumption.}

\textcolor{olive}{The no-anticipation assumption requires that treatment users do not adjust their behavior in advance of a treatment they have not yet been exposed to. Because Swift endorsed Joe Biden in the 2020 election, we cannot fully rule out the possibility that fans anticipated her endorsement of the Democratic candidate in 2024. However, the exact timing of the endorsement was unknown in advance, even to the Harris campaign team \cite{wsj2024swift}. Moreover, the parallel trends test and the time-series plot (Figure~\ref{fig:parallel-trends}) show no significant increase in political commenting among fans in the pre-endorsement period, indicating that anticipation, if present, did not meaningfully shift behavior before the endorsement.}

\textcolor{olive}{SUTVA requires that each user's outcome depend only on that user's own treatment, rather than on the treatment of other users. Because we use observational data, we cannot guarantee that control users were entirely unexposed to the endorsement. However, their exposure was likely substantially lower than that of Swift fans, for whom the endorsement was personally relevant and widely shared in communities they regularly visited. Our findings regarding fan involvement further support this interpretation (Section 5.3). Treatment and control groups may also interact and influence one another across the platform. We discussed these potential issues in the discussion and limitations section. Importantly, any spillover exposure among the control group would attenuate the observed differences, meaning our findings are conservative estimates of the true effect.}

\section{Analysis}
We adopt a Difference-in-Differences (DiD) design. DiD compares how the outcome changes before and after a treatment event for the treatment group, relative to the same change in a control group.
\textcolor{olive}{In the current study, since the outcome variable (i.e. political commenting) is an overdispersed count variable, we use a Negative Binomial regression (see Appendix E for detailed justification).} We include both control groups in the model, with Swift fans as the reference group. This allows us to estimate the mobilization effect among Swift fans relative to each control group simultaneously. \textcolor{olive}{Each model is estimated using the full user-day panel, with all users and all 121 days included jointly. Standard errors are clustered at the user level to account for the fact that a given user's daily comments are correlated over time \cite{bertrand2004much}. Clustering allows this correlation in the error term within each user, preventing underestimating standard errors and overstating significance.}

To estimate the causal effect of the endorsement on political commenting (RQ1), we construct the following model:

\begin{equation}
\begin{split}
  \log(y_{it}) =\ & \alpha_i + \beta_1 \text{post}_t + \beta_2\, \text{music}_i \times \text{post}_t \\
  & + \beta_3\, \text{celeb}_i \times \text{post}_t + \epsilon_{it}
\end{split}
\label{eq:1}
\end{equation}

\noindent where $y_{it}$ is the political comment count for user $i$ on day $t$. $\alpha_i$ is the user fixed effect, which absorbs stable, time-invariant individual differences in baseline engagement levels \cite{datta2018changing, kang2021partisan}. $\text{post}_t$ is the post-endorsement indicator equal to 1 for every day on or after the endorsement date and 0 for every day before. $\text{music}_i$ is a binary indicator equal to 1 for r/Music control users. $\text{celeb}_i$ is a binary indicator equal to 1 for celebrity fan control users. Both equal 0 for Taylor Swift fans, who serve as the reference group. $\beta_1$ captures the post-endorsement change in political commenting for Swift fans. $\beta_2$ captures the difference in post-endorsement change between r/Music control users and Swift fans. $\beta_3$ captures the same difference between celebrity fan control users and Swift fans. A negative $\beta_2$ or $\beta_3$ indicates that the respective control group increased their political commenting less than Swift fans after the endorsement. We report $-\beta_2$ and $-\beta_3$ as the fan mobilization effects relative to each control group.

To address RQ2a and RQ2b, we use a difference-in-difference-in-differences (DDD) design following \citeauthor{gilje2019does} \shortcite{gilje2019does}, and \citeauthor{kang2021partisan} \shortcite{kang2021partisan}, allowing the mobilization effect to vary across ideology groups. A DDD design extends the standard DiD by adding a third dimension along which the treatment effect may vary. In our case, this third dimension is users' ideology. The model takes the form:

\begin{equation}
\begin{split}
  \log(y_{it}) =\ & \alpha_i + \beta_1 \text{post}_t + \beta_2\, \text{ideo}_i \times \text{post}_t \\
  & + \beta_3\, \text{music}_i \times \text{post}_t + \beta_4\, \text{celeb}_i \times \text{post}_t \\
  & + \beta_5\, \text{music}_i \times \text{ideo}_i \times \text{post}_t \\ 
  & + \beta_6\, \text{celeb}_i \times \text{ideo}_i \times \text{post}_t + \epsilon_{it}
\end{split}
\label{eq:2}
\end{equation}

Equation~\ref{eq:2} interacts a categorical ideology indicator ($\text{ideo}_i$: left-leaning, centrist, right-leaning, or users without known ideology) with $\text{music}_i$, $\text{celeb}_i$, and $\text{post}_t$. One ideology group is set as the reference group. $\beta_1$ captures the post-endorsement change for Swift fans of the reference ideology group. $\beta_2$ captures how the post-endorsement change for Swift fans of each non-reference ideology group differs from that of Swift fans of reference ideology. $\beta_3$ captures how post-endorsement change differs for r/Music control users relative to Swift fans of the reference ideology group. $\beta_4$ captures the same difference for celebrity fan control users. $\beta_3$ and $\beta_4$ are the DiD estimates for the reference ideology group. $\beta_5$ and $\beta_6$ capture how the fan–control difference differs for each non-reference ideology group relative to the reference ideology group.

Our research questions concern whether each ideology group of Swift fans changed their political commenting relative to control users of the same ideology. $\beta_3$ and $\beta_4$ capture the post-endorsement difference between each control group and Swift fans of the reference ideology. Since both coefficients are defined as control users minus Swift fans, we report $-\beta_3$ and $-\beta_4$ so that a positive value directly represents the fan mobilization effect. We estimate this model separately for comments in left-leaning, centrist, and right-leaning subreddits to address RQ2b.

To evaluate H1 and H2, we again use the DDD design \cite{gilje2019does, kang2021partisan}. For H1, we allow the mobilization effect to vary with fan involvement ($\text{faninv}_i$) (Equation 3). For H2, we allow the mobilization effect to vary with political involvement ($\text{polinv}_i$) (Equation 4):

\begin{equation}
\begin{split}
  \log(y_{it}) =\ & \alpha_i + \beta_1 \text{post}_t + \beta_2\, \text{faninv}_i \times \text{post}_t \\
  & + \beta_3\, \text{music}_i \times \text{post}_t + \beta_4\, \text{celeb}_i \times \text{post}_t \\
  & + \beta_5\, \text{music}_i \times \text{faninv}_i \times \text{post}_t \\
  & + \beta_6\, \text{celeb}_i \times \text{faninv}_i \times \text{post}_t + \epsilon_{it}
\end{split}
\label{eq:3}
\end{equation}

\begin{equation}
\begin{split}
  \log(y_{it}) =\ & \alpha_i + \beta_1 \text{post}_t + \beta_2\, \text{polinv}_i \times \text{post}_t \\
  & + \beta_3\, \text{music}_i \times \text{post}_t + \beta_4\, \text{celeb}_i \times \text{post}_t \\
  & + \beta_5\, \text{music}_i \times \text{polinv}_i \times \text{post}_t \\
  & + \beta_6\, \text{celeb}_i \times \text{polinv}_i \times \text{post}_t + \epsilon_{it}
\end{split}
\label{eq:4}
\end{equation}

In both Equations 3 and 4, $\beta_2$ captures how the involvement measure moderates the post-endorsement change in political commenting for Swift fans (the reference group). $\beta_5$ and $\beta_6$ capture whether that moderation differs for each control group relative to Swift fans. Testing H1 and H2 therefore proceeds in two steps: first, we examine whether the mobilization effect varies with involvement (i.e., whether $\beta_2$ is significant); second, we examine whether this variation is specific to fans (i.e., whether $\beta_5$ and $\beta_6$ are significant).

\section{Results}
\subsection{RQ1: Overall Mobilization Effect}
We estimate fans' post-endorsement change in political commenting relative to both control groups simultaneously. Relative to r/Music control users, Swift fans did not significantly change their political commenting after the endorsement ($\beta = 0.020$, $\textit{SE} = 0.021$, $p = 0.350$). However, relative to celebrity fan control users, Swift fans showed a significant increase of 12.5\% ($\beta = 0.118$, $\textit{SE} = 0.024$, $p < 0.001$). The divergence across the two comparisons suggests the result is sensitive to the choice of the control group. We discuss potential reasons for this divergence in the discussion section. \textcolor{olive}{We also examine the overall mobilization effect using varying time windows. The results are included in Appendix F.}

\subsection{RQ2a \& RQ2b: Mobilization by Ideology}
RQ2a examines whether the endorsement mobilized fans with different ideologies, while RQ2b examines the direction of mobilization across different political communities (i.e., left-leaning, right-leaning, and centrist subreddits). 

\begin{figure}[H]
  \centering
  \includegraphics[width=\columnwidth]{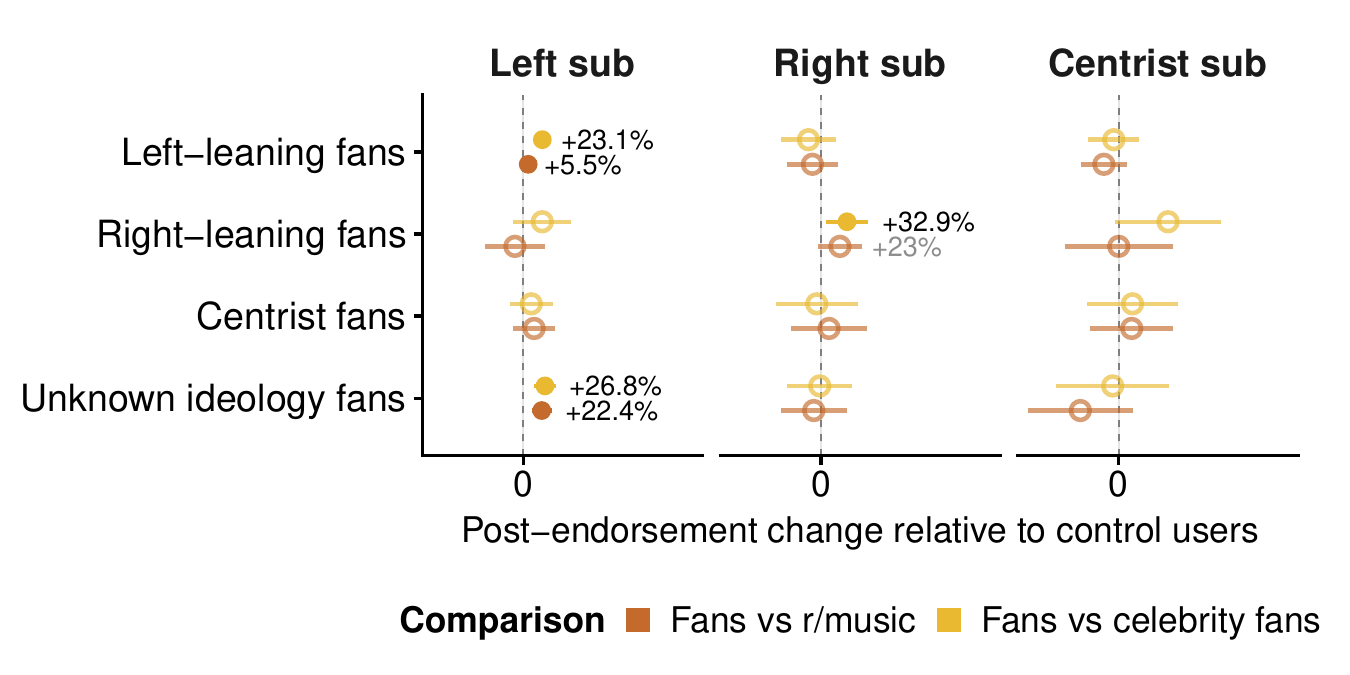}
  \caption{Post-endorsement change in political commenting by fan
           ideology and subreddit ideology. Points show fans' change relative to control users with the same ideology with 95\% CIs. Filled points are
           statistically significant; open points are not.}
  \label{fig:fig_ideology_did_3group_combined}
\end{figure}

Figure~\ref{fig:fig_ideology_did_3group_combined} shows the changes in Swift fans' political commenting in ideologically different political subreddits compared to control users with the same ideologies (derived by exponentiating the regression coefficients). Answering RQ2a, overall, the endorsement significantly mobilized left-leaning, right-leaning, and fans without known ideology, while failing to mobilize centrist fans.

Answering RQ2b, the direction of mobilization differs across ideologies. As shown in Figure~\ref{fig:fig_ideology_did_3group_combined}, in left-leaning subreddits, left-leaning Swift fans increased their political commenting significantly relative to left-leaning r/Music control users ($\beta = 0.054$, $\textit{SE} = 0.025$, $p < 0.05$, +5.5\%) and relative to left-leaning celebrity fan control users ($\beta = 0.208$, $\textit{SE} = 0.028$, $p < 0.001$, +23.1\%). Fans without known ideology showed an even larger increase relative to r/Music control users ($\beta = 0.202$, $\textit{SE} = 0.056$, $p < 0.001$, +22.4\%) and relative to celebrity fan control users without known ideology ($\beta = 0.237$, $\textit{SE} = 0.059$, $p < 0.001$, +26.8\%). Neither centrist nor right-leaning Swift fans significantly changed their political commenting in left-leaning subreddits relative to either control group.

In right-leaning subreddits, 
right-leaning Swift fans increased their political commenting relative to right-leaning celebrity fan control users ($\beta = 0.284$, $\textit{SE} = 0.120$, $p < 0.05$, +32.9\%). The same pattern was marginally significant relative to right-leaning r/Music control users ($\beta = 0.207$, $\textit{SE} = 0.121$, $p =  0.08$, +23.0\%). No other ideological fan group showed a significant change in right-leaning subreddits. In centrist subreddits, no ideological fan group showed a significant change relative to either control group.

\subsection{H1: Mobilization by Fan Involvement}
We test whether the endorsement mobilization effect varied with fan involvement. Among Swift fans, a one-unit increase in fan involvement was associated with an 8.4\% increase in political commenting after the endorsement ($\beta = 0.081$, $\textit{SE} = 0.013$, $p < 0.001$). This moderation is significantly smaller among r/Music control users ($\beta = -0.081$, $\textit{SE} = 0.017$, $p < 0.001$) or among celebrity fan control users ($\beta = -0.068$, $\textit{SE} = 0.019$, $p < 0.001$). This result indicates that the moderation effect of fan involvement on political commenting was specific to Swift fans. H1 is supported. This result further confirms that the mobilization effect is dependent on involvement in Swift fan communities, not on involvement in communities in general. Figure~\ref{fig:involvement} panel A shows the moderation effect of fan involvement on political commenting.

\subsection{H2: Mobilization by Political Involvement}
\begin{figure}[H]
  \centering
  \includegraphics[width=\columnwidth]{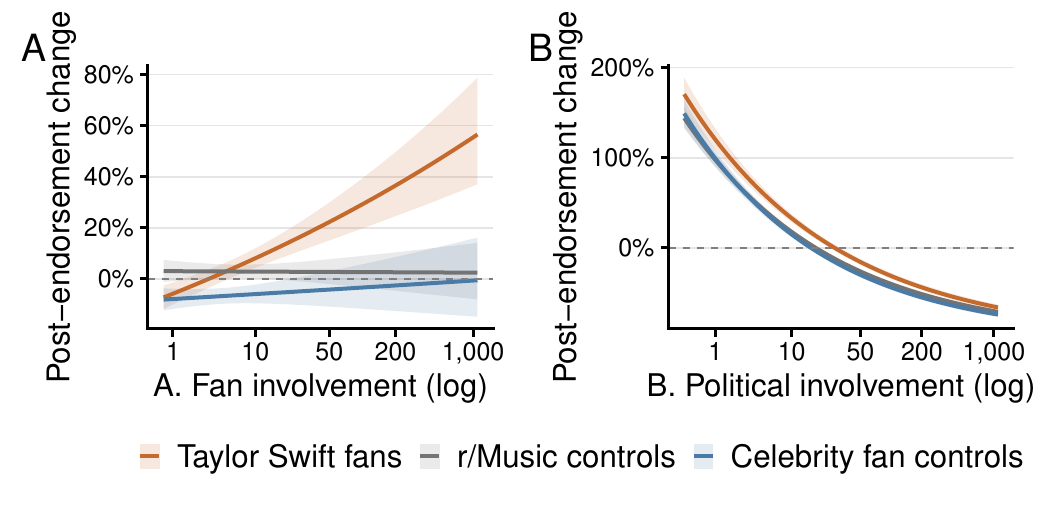}
  \caption{Predicted post-endorsement change in political commenting by
           involvement measures. Panel~A: fan involvement (H1);
           Panel~B: political involvement (H2). Lines show
           predicted percent change relative to each user's
           pre-endorsement baseline with 95\% confidence intervals,
           derived from Equations~\ref{eq:3} and~\ref{eq:4}. Y-axis percent values are obtained by exponentiating the
           model's log-scale predictions. The x-axis shows the involvement measure on a log
           scale.}
  \label{fig:involvement}
\end{figure}

Among Swift fans, political involvement was negatively associated with post-endorsement change in political commenting ($\beta = -0.296$, $\textit{SE} = 0.010$, $p < 0.001$): each unit increase in political involvement was associated with a 25.6\% decrease in political commenting after the endorsement. However, this pattern was not specific to Swift fans. The moderation effect for r/Music control users did not significantly differ from swift fans' ($\beta = -0.008$, $\textit{SE} = 0.013$, $p = 0.553$), so did the moderation for celebrity fan control users ($\beta = -0.026$, $\textit{SE} = 0.014$, $p = 0.068$). All three groups showed the same negative relationship between political involvement and post-endorsement change in political commenting, indicating a general ceiling effect: users already active in political communities had less room to increase regardless of endorsement exposure. H2 is not supported. Figure~\ref{fig:involvement} panel B shows the moderation effect of political involvement on political commenting. The full regression tables of all results are available in Appendix H.

\section{Discussion}
This study provides causal evidence for the mobilization effect of Taylor Swift’s 2024 political endorsement. At the aggregate level, the overall mobilization effect is sensitive to the choice of the control group. Relative to r/Music control users, Swift fans did not change their political engagement. Relative to celebrity fan control users, Swift fans significantly increased their engagement. One possible explanation for this mixed result is differential exposure to the endorsement. \textcolor{olive}{In the data, we find that among users who commented in a Swift community during the 12 months before the endorsement, 8.05\% also commented in r/Music, compared with 3.78\% who commented in one of the three celebrity fan communities. These users who were active in both Swift communities and  r/Music can introduce discussion of the endorsement that other r/Music users may encounter. However, in our experiment design, by construction, there is no overlap between users in the treatment and control groups.} On the endorsement day, we identified multiple Swift-related posts in r/Music, while the three celebrity fan subreddits (r/ariheads, r/Eminem, r/bangtan) had none. This observation suggests that r/Music users may have encountered discussions of the endorsement within their own community. If r/Music users were indirectly exposed to the endorsement through these community discussions, the r/Music comparison may attenuate the estimated mobilization effect. 

The mobilization effect was stronger among Swift fans who were more involved in their fan communities: the more involved fans were, the more they increased their political engagement after the endorsement. This aligns with parasocial relationship theory, which suggests that stronger attachment to a celebrity increases susceptibility to that celebrity’s influence \cite{brown2015examining}. This finding also strengthens our confidence that the endorsement itself, and not concurrent events, drove the observed increase in fans' political engagement. If broader political events were solely responsible, we would not expect the effect to vary with levels of fan involvement of Swift fans specifically. 

Political involvement did not have a moderation effect specific to the Swift fan group. Higher political involvement was associated with smaller post-endorsement increases in political engagement across both Swift fans and control groups. This suggests a general ceiling effect in political engagement rather than an endorsement-specific effect.

When examining fans by their pre-existing political ideologies, left-leaning fans, right-leaning fans, and fans without known ideology all significantly increased their political engagement following the endorsement. The mobilization across both ideologically aligned (left-leaning) and ideologically misaligned (right-leaning) fans indicates that attachment to the celebrity, rather than agreement with her political stance, was the primary driver of political engagement. However, their increased political engagement was directional.

Left-leaning fans concentrated their increased engagement only in left-leaning political communities, while right-leaning fans increased their engagement only in right-leaning political communities. These findings align with research on political homophily and selective exposure. Political homophily describes the tendency for individuals to interact more frequently with others who share their political views \cite{bond2022political}. Selective exposure suggests that people tend to seek out information that reinforces existing beliefs and avoid those that challenge them \cite{stroud2010polarization}. Both theories predict that, when activated by a politically charged message, individuals will channel their engagement toward ideologically congenial spaces where they could expect agreement and validation. 

Importantly, the increased engagement of right-leaning fans in right-leaning communities may also reflect psychological reactance. \textcolor{olive}{The triggering of reactance is most likely to occur among people whose existing beliefs oppose the persuasive appeal \cite{ma2019psychological}. Although our data cannot directly test this mechanism, psychological reactance often predicts behavioral reactions. 
When individuals perceive a threat to their political identity, they respond by engaging more forcefully rather than withdrawing \cite{brehm2013psychological}. In a political context, research has indicated that some mobilization strategies, such as candidates’ use of social pressure to encourage turnout, produced backlash against that candidate, increasing negative affect and the likelihood of voting against them \cite{matland2013experimental}. Taylor Swift’s endorsement of a Democratic candidate may have elicited a similar reactance for right-leaning fans, who received a politically charged message from a celebrity they followed but politically disagreed with. In response, these fans may have increased their engagement in ideologically aligned political communities to reaffirm and defend their political identity.}

Fans without known ideology, who make up the majority of the fan group, showed a large directional mobilization to left-leaning political subreddits. Because these fans lacked ideological commitments, this shift cannot be explained by political homophily. Instead, the endorsement itself appears to have shaped where they directed their political engagement. They channeled political engagement toward spaces where Swift's endorsement message was favorably received. This finding suggests a persuasive dimension to the CPE's effect: when fans lack prior ideological commitments, celebrity endorsement may not only mobilize engagement but also direct it toward the endorser's preferred political camp.

\textcolor{olive}{A potential concern is that increased participation within a type of political community may not mean ideologically aligned participation, since a fan could become more active there while voicing disagreement. As a robustness check, we re-estimate the models using only upvoted comments (Appendix G). We find that left-leaning fans and fans without known ideology increased upvoted commenting in left-leaning subreddits, whereas right-leaning fans increased their upvoted commenting in right-leaning subreddits, indicating ideologically aligned participation.}

The absence of a mobilization effect among centrist fans is also noteworthy. Centrist fans differ from other groups. Unlike left-leaning and right-leaning fans, they lack strong ideological commitments to either side and therefore may not have the ideological motivation that drives participation in politically congenial communities. Unlike fans without known ideology, centrist fans are politically active enough for their ideology to be estimated from their prior political behavior. Prior research suggests that politically active individuals are less likely to rely on celebrity endorsements as cues for political participation \cite{veer2010if}. Consistent with this argument, centrist fans may have already formed stable political participation habits, making them less responsive to the endorsement as a mobilizing cue.

These directional findings show that celebrity endorsement appears to mobilize rather than convert. Fans with pre-existing ideological commitments channeled their increased political engagement into spaces that matched their prior ideologies. The endorsement did not move ideologically misaligned fans toward the endorsed candidate's political camp. Instead, it reinforced their participation in spaces where their existing views would be supported. Fans without a known ideology, however, were an exception. They were mobilized into left-leaning communities, suggesting that celebrity endorsement may draw new political engagement among fans without established political ideologies toward the endorser’s preferred political camp.

\section{Limitations and Future Work}
This study focuses on a single celebrity endorsement. Taylor Swift is a super-celebrity \cite{jackson2025taylor}, which is precisely what makes her endorsement a strong test of celebrity political influence. \textcolor{olive}{Effects may differ for less prominent celebrities and across audiences with varying levels of fan attachment. Future research can apply similar methods to other celebrities and fandoms to assess whether the mobilization effects identified here extend beyond this case.}

This study relies on Reddit data, which constrains the generalizability of our findings. Although Swift has one of the largest fan communities on Reddit, Reddit users are not representative of the broader population of Swift fans or of voters more generally.

Another concern is that our classification of ideologies relies on behavioral data. Fans without sufficient prior activity in political subreddits cannot be assigned an ideology estimate, but they may still hold political ideologies that they do not show on Reddit. Their mobilization into left-leaning communities may therefore reflect a pre-existing left-leaning orientation not visible in their prior behavior. \textcolor{olive}{In addition, classification performance is lower for centrist users than for users in the other two ideological groups, potentially reflecting more complex or less distinctive behavioral patterns among centrists (see Appendix A). We therefore interpret the null findings for centrist fans cautiously, as we cannot determine whether these fans were genuinely unmobilized or whether the weaker classification of this sub-group obscured a real effect.}

\textcolor{olive}{Because we use observational data, we cannot guarantee that control users were entirely unexposed to the endorsement. Some control users may have encountered it through news coverage or discussions in their own communities. However, they were likely exposed to it much less than Swift fans. If some control users were exposed to the endorsement, this would attenuate the observed difference between fans and control users, meaning our estimates are likely conservative. Treatment and control groups may also interact and influence one another across the platform. Such spillover would likewise blur the distinction between treated and untreated users and, if anything, work against detecting a mobilization effect. Our estimates should therefore be read as lower bounds on the true effect.}

\textcolor{olive}{A further concern is the presence of AI-generated bots. Although we removed known bots, increasingly sophisticated AI-driven accounts may be difficult to detect, and prior research indicates that bot activity is especially prevalent during elections \cite{ng2025global}. Nevertheless, we believe that such activity is unlikely to substantially bias our findings. Our DiD design estimates the mobilization effect from how much commenting of the same user changed around the endorsement, and whether that change differed between fans and control users. Bots would bias this estimate only if their political activity changed around the endorsement, and the change was different between the control and fan group. Furthermore, we retain only users with a community score greater than 1, which helps exclude low-quality and potentially inauthentic accounts. Our robustness analysis restricted to upvoted comments (Appendix G) provides an additional safeguard. Because this measure counts only comments the community approved, it discounts inauthentic comments that fail to resonate with genuine users. However, we note AI bots as a growing concern. As generative AI advances, automated activity may pose a more serious threat to the validity of behavioral social media research, and future work should develop stronger methods for detecting it.}

Finally, the primary outcome in this study is political commenting, not actual voter turnout. Although online commenting has been considered as a precursor to offline participation \cite{gil2014social}, it does not directly measure whether fans voted, which is especially important in an election context. 

\section{Conclusion}
Political communication today occurs in a deeply polarized environment, where campaigns struggle to reach people beyond their existing supporters. CPE is appealing because celebrities can gain attention across these divides and potentially mobilize audiences that traditional political messages cannot reach. Using Taylor Swift’s 2024 endorsement of Kamala Harris as a quasi-experiment, this study examines the mobilization effect of CPE. Aggregate results were sensitive to the choice of the control group. Relative to r/Music control users, Swift fans showed no significant change in political engagement. Relative to celebrity fan control users, Swift fans significantly increased their political engagement. Examining by ideology reveals that the endorsement mobilized left-leaning, right-leaning fans, and fans without known ideology, indicating that attachment to the celebrity, rather than agreement with her political stance, drove engagement. The direction of mobilization largely followed fans' pre-existing political ideologies: left-leaning fans engaged more in left-leaning communities, while right-leaning fans engaged more in right-leaning communities. Fans without known ideology, notably, were mobilized into left-leaning communities, signaling potential new engagement in the endorser's political camp. Mobilization was strongest among fans deeply involved in fan communities. These findings provide causal evidence for the impact of CPE.

\bibliography{aaai2026}

@article{ng2025global,
  title={A global comparison of social media bot and human characteristics},
  author={Ng, Lynnette Hui Xian and Carley, Kathleen M},
  journal={Scientific Reports},
  volume={15},
  number={1},
  pages={10973},
  year={2025},
  publisher={Nature Publishing Group UK London}
}

@article{matland2013experimental,
  title={An experimental test for “backlash” against social pressure techniques used to mobilize voters},
  author={Matland, Richard E and Murray, Gregg R},
  journal={American Politics Research},
  volume={41},
  number={3},
  pages={359--386},
  year={2013},
  publisher={SAGE Publications Sage CA: Los Angeles, CA}
}

@article{brehm1966theory,
  title={A theory of psychological reactance.},
  author={Brehm, Jack W},
  year={1966},
  publisher={Academic press}
}

@book{cameron2013regression,
  title={Regression analysis of count data},
  author={Cameron, Adrian Colin and Trivedi, Pravin K},
  number={53},
  year={2013},
  publisher={Cambridge university press}
}

@book{klar2016independent,
  author    = {Klar, Samara and Krupnikov, Yanna},
  title     = {Independent Politics: How American Disdain for Parties Leads to Political Inaction},
  year      = {2016},
  publisher = {Cambridge University Press},
  address   = {Cambridge}
}

@article{ryan2015we,
  title={Why we should not be indifferent to specification choices for difference-in-differences},
  author={Ryan, Andrew M and Burgess Jr, James F and Dimick, Justin B},
  journal={Health services research},
  volume={50},
  number={4},
  pages={1211--1235},
  year={2015},
  publisher={Wiley Online Library}
}

@article{wing2018designing,
  title={Designing difference in difference studies: best practices for public health policy research},
  author={Wing, Coady and Simon, Kosali and Bello-Gomez, Ricardo A},
  journal={Annual review of public health},
  volume={39},
  pages={453--469},
  year={2018},
  publisher={Annual Reviews}
}

@article{mcdevitt1998second,
  title={Second chance political socialization:“Trickle-up” effects of children on parents},
  author={McDevitt, Michael and Chaffee, Steven H},
  journal={Engaging the public: How government and the media can reinvigorate American democracy},
  pages={57--66},
  year={1998},
  publisher={Rowman \& Littlefield Lanham, MD}
}

@article{friedrich2019celebrity,
  title={Celebrity political endorsement and young voters in Europe: A five-country comparison on celebrity support effectiveness in the European Elections},
  author={Friedrich, Katja and Nitsch, Cordula},
  journal={International Journal of Communication},
  volume={13},
  pages={21--21},
  year={2019}
}

@article{garthwaite2013can,
  title={Can celebrity endorsements affect political outcomes? Evidence from the 2008 US democratic presidential primary},
  author={Garthwaite, Craig and Moore, Timothy J},
  journal={The journal of law, economics, \& organization},
  volume={29},
  number={2},
  pages={355--384},
  year={2013},
  publisher={Oxford University Press}
}

@article{chou2015celebrity,
  title={Celebrity political endorsement effects: A perspective on the social distance of political parties},
  author={Chou, Hsuan-Yi},
  journal={International Journal of Communication},
  volume={9},
  pages={24--24},
  year={2015}
}

@article{wang2022liking,
  title={Liking versus commenting on online news: Effects of expression affordances on political attitudes},
  author={Wang, Jinping and Sundar, S Shyam},
  journal={Journal of Computer-Mediated Communication},
  volume={27},
  number={6},
  pages={zmac018},
  year={2022},
  publisher={Oxford University Press}
}

@article{driessens2013celebrity,
  title={Celebrity capital: redefining celebrity using field theory},
  author={Driessens, Olivier},
  journal={Theory and society},
  volume={42},
  number={5},
  pages={543--560},
  year={2013},
  publisher={Springer}
}

@article{chen2024metoo,
  title={\# MeToo on Twitter: The migration of celebrity capital and social capital in online celebrity advocacy},
  author={Chen, Li and Liebler, Carol M},
  journal={New Media \& Society},
  volume={26},
  number={9},
  pages={5403--5422},
  year={2024},
  publisher={SAGE Publications Sage UK: London, England}
}

@article{austin2008celebrity,
  title={Celebrity endorsements and their potential to motivate young voters},
  author={Austin, Erica Weintraub and Vord, Rebecca Van de and Pinkleton, Bruce E and Epstein, Evan},
  journal={Mass communication and society},
  volume={11},
  number={4},
  pages={420--436},
  year={2008},
  publisher={Taylor \& Francis}
}

@article{driessens2013celebritization,
  title={The celebritization of society and culture: Understanding the structural dynamics of celebrity culture},
  author={Driessens, Olivier},
  journal={International journal of cultural studies},
  volume={16},
  number={6},
  pages={641--657},
  year={2013},
  publisher={Sage Publications Sage UK: London, England}
}

@misc{pew2007oprah,
  author={{Pew Research Center}},
  title={The Oprah Factor and Campaign 2008: Do Political Endorsements Matter?},
  howpublished={\url{https://www.pewresearch.org/politics/2007/09/20/the-oprah-factor-and-campaign-2008/}},
  year={2007}
}

@article{brown2015examining,
  title={Examining four processes of audience involvement with media personae: Transportation, parasocial interaction, identification, and worship},
  author={Brown, William J},
  journal={Communication Theory},
  volume={25},
  number={3},
  pages={259--283},
  year={2015},
  publisher={Oxford University Press}
}

@article{brown2003social,
  title={Social influence of an international celebrity: Responses to the death of Princess Diana},
  author={Brown, William J and Basil, Michael D and Bocarnea, Mihai C},
  journal={Journal of communication},
  volume={53},
  number={4},
  pages={587--605},
  year={2003},
  publisher={Wiley Online Library}
}

@article{van2004imagining,
  title={Imagining the fan democracy},
  author={Van Zoonen, Liesbet},
  journal={European journal of communication},
  volume={19},
  number={1},
  pages={39--52},
  year={2004},
  publisher={Sage Publications}
}

@article{nicholson2012polarizing,
  title={Polarizing cues},
  author={Nicholson, Stephen P},
  journal={American journal of political science},
  volume={56},
  number={1},
  pages={52--66},
  year={2012},
  publisher={Wiley Online Library}
}

@article{van2018partisan,
  title={The partisan brain: An identity-based model of political belief},
  author={Van Bavel, Jay J and Pereira, Andrea},
  journal={Trends in cognitive sciences},
  volume={22},
  number={3},
  pages={213--224},
  year={2018},
  publisher={Elsevier}
}

@article{pease2008oprah,
  title={The Oprah factor: The effects of a celebrity endorsement in a presidential primary campaign},
  author={Pease, Andrew and Brewer, Paul R},
  journal={The international journal of press/politics},
  volume={13},
  number={4},
  pages={386--400},
  year={2008},
  publisher={SAGE Publications Sage CA: Los Angeles, CA}
}

@article{wood2007political,
  title={Political star power and political parties: Does celebrity endorsement win first-time votes?},
  author={Wood, Natalie T and Herbst, Kenneth C},
  journal={Journal of political marketing},
  volume={6},
  number={2-3},
  pages={141--158},
  year={2007},
  publisher={Taylor \& Francis}
}

@misc{cbsnews2024swift,
  author={{CBS News}},
  title={Taylor Swift drove 405,999 visitors to vote.gov in 24 hours after Kamala Harris endorsement},
  howpublished={\url{https://www.cbsnews.com/news/taylor-swift-kamala-harris-endorsement-vote-gov/}},
  year={2024}
}

@article{ma2019psychological,
  title={Psychological reactance from reading basic facts on climate change: The role of prior views and political identification},
  author={Ma, Yanni and Dixon, Graham and Hmielowski, Jay D},
  journal={Environmental Communication},
  volume={13},
  number={1},
  pages={71--86},
  year={2019},
  publisher={Taylor \& Francis}
}

@misc{wsj2024swift,
  author       = {{The Wall Street Journal}},
  title        = {No, {Taylor Swift} Did Not Coordinate Her {Kamala Harris} Endorsement With the Campaign},
  howpublished = {\url{https://www.wsj.com/politics/elections/taylor-swift-kamala-harris-instagram-endorsement-debate-f085c0f2}},
  year         = {2024}
}

@misc{variety2024spotify,
  author={Variety},
  title={Spotify Wrapped 2024: Taylor Swift is Most-Streamed Artist},
  howpublished={\url{https://variety.com/2024/music/news/spotify-wrapped-2024-taylor-swift-1236233812/}},
  year={2024}
}

@article{jackson2025taylor,
  title={Taylor Swift as a potential celebrity political endorser},
  author={Jackson, David J and Nownes, Anthony J and Norton, Thomas},
  journal={American Politics Research},
  volume={53},
  number={1},
  pages={48--54},
  year={2025},
  publisher={SAGE Publications Sage CA: Los Angeles, CA}
}

@article{driessen2022campaign,
  title={Campaign problems: How fans react to Taylor Swift’s controversial political awakening},
  author={Driessen, Simone},
  journal={American Behavioral Scientist},
  volume={66},
  number={8},
  pages={1060--1074},
  year={2022},
  publisher={SAGE Publications Sage CA: Los Angeles, CA}
}

@inproceedings{baumgartner2020pushshift,
  title={The pushshift reddit dataset},
  author={Baumgartner, Jason and Zannettou, Savvas and Keegan, Brian and Squire, Megan and Blackburn, Jeremy},
  booktitle={Proceedings of the international AAAI conference on web and social media},
  volume={14},
  pages={830--839},
  year={2020}
}

@article{datta2018changing,
  title={Changing their tune: How consumers’ adoption of online streaming affects music consumption and discovery},
  author={Datta, Hannes and Knox, George and Bronnenberg, Bart J},
  journal={Marketing Science},
  volume={37},
  number={1},
  pages={5--21},
  year={2018},
  publisher={INFORMS}
}

@inproceedings{kang2021partisan,
  title={Partisan responses to fact-checking in online news platforms: Evidence from a political rumor about the North Korean leader},
  author={Kang, TaeYoung and Sim, Jaeung},
  booktitle={Proceedings of the International AAAI Conference on Web and Social Media},
  volume={15},
  pages={266--277},
  year={2021}
}

@article{bond2022political,
  title={Political homophily in a large-scale online communication network},
  author={Bond, Robert M and Sweitzer, Matthew D},
  journal={Communication Research},
  volume={49},
  number={1},
  pages={93--115},
  year={2022},
  publisher={SAGE Publications Sage CA: Los Angeles, CA}
}

@article{stroud2010polarization,
  title={Polarization and partisan selective exposure},
  author={Stroud, Natalie Jomini},
  journal={Journal of communication},
  volume={60},
  number={3},
  pages={556--576},
  year={2010},
  publisher={Oxford University Press}
}

@misc{swift2024endorsement,
  author       = {Swift, Taylor},
  title        = {Instagram post endorsing Kamala Harris},
  year         = {2024},
  month        = {September},
  howpublished = {\url{https://www.instagram.com/p/C_wtAOKOW1z/}}
}

@article{gil2014social,
  title={Social media, political expression, and political participation: Panel analysis of lagged and concurrent relationships},
  author={Gil de Z{\'u}{\~n}iga, Homero and Molyneux, Logan and Zheng, Pei},
  journal={Journal of communication},
  volume={64},
  number={4},
  pages={612--634},
  year={2014},
  publisher={Oxford University Press}
}

@article{barbera2015tweeting,
  title={Tweeting from left to right: Is online political communication more than an echo chamber?},
  author={Barber{\'a}, Pablo and Jost, John T and Nagler, Jonathan and Tucker, Joshua A and Bonneau, Richard},
  journal={Psychological science},
  volume={26},
  number={10},
  pages={1531--1542},
  year={2015},
  publisher={Sage Publications Sage CA: Los Angeles, CA}
}

@inproceedings{rajadesingan2021political,
  title={Political discussion is abundant in non-political subreddits (and less toxic)},
  author={Rajadesingan, Ashwin and Budak, Ceren and Resnick, Paul},
  booktitle={Proceedings of the International AAAI Conference on Web and Social Media},
  volume={15},
  pages={525--536},
  year={2021}
}

@book{greenacre2017correspondence,
  title={Correspondence analysis in practice},
  author={Greenacre, Michael},
  year={2017},
  publisher={chapman and hall/crc}
}

@article{stuart2010matching,
  title={Matching methods for causal inference: A review and a look forward},
  author={Stuart, Elizabeth A},
  journal={Statistical science: a review journal of the Institute of Mathematical Statistics},
  volume={25},
  number={1},
  pages={1},
  year={2010}
}

@book{brehm2013psychological,
  title={Psychological reactance: A theory of freedom and control},
  author={Brehm, Sharon S and Brehm, Jack W},
  year={2013},
  publisher={Academic press}
}

@article{gibson2013conceptualizing,
  title={Conceptualizing and measuring participation in the age of the Internet: Is online political engagement really different to offline?},
  author={Gibson, Rachel and Cantijoch, Marta},
  journal={The Journal of Politics},
  volume={75},
  number={3},
  pages={701--716},
  year={2013},
  publisher={Cambridge University Press New York, USA}
}

@article{pingree2007messages,
  title={How messages affect their senders: A more general model of message effects and implications for deliberation},
  author={Pingree, Raymond J},
  journal={Communication theory},
  volume={17},
  number={4},
  pages={439--461},
  year={2007},
  publisher={Oxford University Press}
}

@article{veer2010if,
  title={If Kate voted conservative, would you? The role of celebrity endorsements in political party advertising},
  author={Veer, Ekant and Becirovic, Ilda and Martin, Brett AS},
  journal={European journal of marketing},
  volume={44},
  number={3-4},
  pages={436--450},
  year={2010},
  publisher={Emerald Group Publishing Limited}
}

@article{cacioppo1986central,
  title={Central and peripheral routes to persuasion: An individual difference perspective.},
  author={Cacioppo, John T and Petty, Richard E and Kao, Chuan Feng and Rodriguez, Regina},
  journal={Journal of personality and social psychology},
  volume={51},
  number={5},
  pages={1032},
  year={1986},
  publisher={American Psychological Association}
}

@misc{heitmann2024arcticshift,
  author       = {Heitmann, Arthur},
  title        = {arctic\_shift},
  year         = {2024},
  howpublished = {\url{https://github.com/ArthurHeitmann/arctic_shift/releases/tag/2023_09}},
  note         = {Retrieved January 14, 2024}
}

@article{gilje2019does,
  title={Does local access to finance matter? Evidence from US oil and natural gas shale booms},
  author={Gilje, Erik P},
  journal={Management Science},
  volume={65},
  number={1},
  pages={1--18},
  year={2019},
  publisher={INFORMS}
}

@article{bertrand2004much,
  title={How much should we trust differences-in-differences estimates?},
  author={Bertrand, Marianne and Duflo, Esther and Mullainathan, Sendhil},
  journal={The Quarterly journal of economics},
  volume={119},
  number={1},
  pages={249--275},
  year={2004},
  publisher={MIT Press}
}

@article{chandrasekharan2017you,
  title={You can't stay here: The efficacy of reddit's 2015 ban examined through hate speech},
  author={Chandrasekharan, Eshwar and Pavalanathan, Umashanthi and Srinivasan, Anirudh and Glynn, Adam and Eisenstein, Jacob and Gilbert, Eric},
  journal={Proceedings of the ACM on human-computer interaction},
  volume={1},
  number={CSCW},
  pages={1--22},
  year={2017},
  publisher={ACM New York, NY, USA}
}

\appendix

\section*{Paper Checklist}

\begin{enumerate}

\item For most authors...
\begin{enumerate}
    \item  Would answering this research question advance science without violating social contracts, such as violating privacy norms, perpetuating unfair profiling, exacerbating the socio-economic divide, or implying disrespect to societies or cultures?
    \answerYes{Yes. We only include comments data on the public internet and analyze this data in aggregate without revealing accounts identity.}
  \item Do your main claims in the abstract and introduction accurately reflect the paper's contributions and scope?
    \answerYes{Yes}
   \item Do you clarify how the proposed methodological approach is appropriate for the claims made? 
    \answerYes{Yes}
   \item Do you clarify what are possible artifacts in the data used, given population-specific distributions?
    \answerYes{Yes, see Data and Methods.}
  \item Did you describe the limitations of your work?
    \answerYes{Yes, see Limitations and Future Work.}
  \item Did you discuss any potential negative societal impacts of your work?
    \answerYes{Yes, see Ethical Considerations below.}
      \item Did you discuss any potential misuse of your work?
    \answerYes{Yes, see Ethical Considerations below.}
    \item Did you describe steps taken to prevent or mitigate potential negative outcomes of the research, such as data and model documentation, data anonymization, responsible release, access control, and the reproducibility of findings?
    \answerYes{Yes, see the Data and Methods and Ethical Considerations below.}
  \item Have you read the ethics review guidelines and ensured that your paper conforms to them?
    \answerYes{Yes}
\end{enumerate}

\item Additionally, if your study involves hypotheses testing...
\begin{enumerate}
  \item Did you clearly state the assumptions underlying all theoretical results?
    \answerYes{Yes, our hypotheses and research questions are theoretically derived from past work. We clearly state the assumptions of our analysis.}
  \item Have you provided justifications for all theoretical results?
    \answerYes{Yes.}
  \item Did you discuss competing hypotheses or theories that might challenge or complement your theoretical results?
    \answerYes{Yes, see Discussion}
  \item Have you considered alternative mechanisms or explanations that might account for the same outcomes observed in your study?
    \answerYes{Yes.}
  \item Did you address potential biases or limitations in your theoretical framework?
    \answerYes{Yes.}
  \item Have you related your theoretical results to the existing literature in social science?
    \answerYes{Yes.}
  \item Did you discuss the implications of your theoretical results for policy, practice, or further research in the social science domain?
    \answerYes{Yes.}
\end{enumerate}

\item Additionally, if you are including theoretical proofs...
\begin{enumerate}
  \item Did you state the full set of assumptions of all theoretical results?
    \answerNA{NA}
	\item Did you include complete proofs of all theoretical results?
    \answerNA{NA}
\end{enumerate}

\item Additionally, if you ran machine learning experiments...
\begin{enumerate}
  \item Did you include the code, data, and instructions needed to reproduce the main experimental results (either in the supplemental material or as a URL)?
    \answerYes{Yes, the code and anonymized data necessary to reproduce our results will be released.}
  \item Did you specify all the training details (e.g., data splits, hyperparameters, how they were chosen)?
    \answerNA{NA. We did not train a new model.}
     \item Did you report error bars (e.g., with respect to the random seed after running experiments multiple times)?
    \answerNA{NA. We did not train a new model.}
	\item Did you include the total amount of compute and the type of resources used (e.g., type of GPUs, internal cluster, or cloud provider)?
    \answerNA{NA. We did not use these resources.}
     \item Do you justify how the proposed evaluation is sufficient and appropriate to the claims made? 
    \answerYes{Yes, we justify and validate our evaluation of ideology, see Assessing User and Subreddit Ideology.}
     \item Do you discuss what is ``the cost`` of misclassification and fault (in)tolerance?
    \answerYes{Yes, see Ethical Considerations below.}
  
\end{enumerate}

\item Additionally, if you are using existing assets (e.g., code, data, models) or curating/releasing new assets, \textbf{without compromising anonymity}...
\begin{enumerate}
  \item If your work uses existing assets, did you cite the creators?
    \answerYes{Yes. See Reddit Data.}
  \item Did you mention the license of the assets?
    \answerNA{NA.}
  \item Did you include any new assets in the supplemental material or as a URL?
    \answerYes{Yes.}
  \item Did you discuss whether and how consent was obtained from people whose data you're using/curating?
    \answerYes{Yes, see Ethical Considerations below.}
  \item Did you discuss whether the data you are using/curating contains personally identifiable information or offensive content?
    \answerYes{Yes, see Ethical Considerations below. }
\item If you are curating or releasing new datasets, did you discuss how you intend to make your datasets FAIR?
\answerNA{NA}
\item If you are curating or releasing new datasets, did you create a Datasheet for the Dataset? 
\answerNA{NA}
\end{enumerate}

\item Additionally, if you used crowdsourcing or conducted research with human subjects, \textbf{without compromising anonymity}...
\begin{enumerate}
  \item Did you include the full text of instructions given to participants and screenshots?
    \answerNA{NA}
  \item Did you describe any potential participant risks, with mentions of Institutional Review Board (IRB) approvals?
    \answerNA{NA. Our study was determined not to be human subjects research.}
  \item Did you include the estimated hourly wage paid to participants and the total amount spent on participant compensation?
    \answerNA{NA}
   \item Did you discuss how data is stored, shared, and deidentified?
   \answerNA{NA}
\end{enumerate}

\end{enumerate}

\section*{Ethical Considerations}
As with most computational research using large-scale social media data, we are unable to obtain informed consent from the individual users. We rely on the PushShift and Arctic Shift Reddit dataset, which contains publicly posted comments. While these comments were shared in public forums, users may not have anticipated their data being used for academic research. To mitigate potential privacy risks, we do not release usernames, raw comment text, or any user-level identifiers. We intend to share only aggregate, anonymized data necessary to replicate our findings. We do not share individual-level behavioral traces that could be used to re-identify users.

A potential negative societal impact concerns our ideology classification. Our ideology measure is inferred from users' participation patterns in political subreddits. While our validation achieved 80.38\% accuracy, it is still subject to misclassification. We treat the ideological subgroup findings as suggestive rather than definitive and encourage readers to interpret them with this limitation in mind. In addition, the ideology measure does not capture the full fan population: only 13.5\% of fans receive an ideology assessment. Fans without an assessment may still hold political ideologies that are not reflected in our estimates.

Overall, we believe our approach to data release reduces risks to user privacy while still allowing other researchers to reproduce our findings. 
\section*{Appendix}
\textcolor{olive}{\section{Ideology classification}}
\textcolor{olive}{To turn the continuous ideology scores into three labels (left-leaning, centrist, right-leaning), we need to choose two cut points: a lower cut point separating left-leaning from centrist users, and an upper cut point separating centrist from right-leaning users. We systematically vary possible pairs of cut points and keep the pair that best matches users' self-assigned flair labels. Specifically, we vary the lower cut point from $-0.5$ to $0.5$ in increments of $0.1$ and the width of the centrist band from 0.1 to 0.5 in increments of $0.1$. For each pair of cut points, we check how accurately the cut points recover the three classes: users above the upper cut point should be right-leaning, users below the lower cut point should be left-leaning, and users inside the band should be centrist. The pair of cut points that produces the highest accuracy against the flair labels is $0$ and $0.4$, which we adopt. Under this rule, users with a score below $0$ are labeled left-leaning, above $0.4$ right-leaning, and between 0 and $0.4$ centrist. We also conduct a sensitivity analysis using the second- and third-highest accuracy cut-point pairs ($0.4$ and $0.8$; $0.2$ and $0.7$). We re-estimate the ideology models (Equation 2) using new ideology estimates. Table~\ref{tab:alternative-author-cutpoints} reports the results of sensitivity checks. The results remain consistent with findings from the main analysis.}
\begin{table}[H]
\centering
\caption{Sensitivity Checks: Post-endorsement change (\%) using alternative ideology cut points}
\label{tab:alternative-author-cutpoints}
\begin{threeparttable}
\small  
\setlength{\tabcolsep}{1.5pt}
\renewcommand{\arraystretch}{0.95}

\begin{tabular}{@{}lcccccc@{}}
\toprule
& \multicolumn{2}{c}{Left subs}
& \multicolumn{2}{c}{Right subs}
& \multicolumn{2}{c}{Centrist subs} \\
\cmidrule(lr){2-3}
\cmidrule(lr){4-5}
\cmidrule(lr){6-7}
Fan ideo & Music & Celeb & Music & Celeb & Music & Celeb \\
\midrule

\multicolumn{7}{@{}l}{\textit{Cut points 0.2 and 0.7}} \\[2pt]

Left
& $+5.9^{*}$ & $+22.9^{***}$
& $-7.8$ & $-11.5$
& $-11.4$ & $-5.1$ \\

Right
& $-18.6$ & $+25.2$
& $+13.5$ & $+31.5^{*}$
& $-30.7$ & $+121.5$ \\

Centrist
& $+1.5$ & $-3.8$
& $+41.2$ & $+20.3$
& $+54.8$ & $+56.9$ \\

Unknown
& $+22.5^{***}$ & $+26.5^{***}$
& $-7.4$ & $-1.0$
& $-34.1$ & $-3.6$ \\

\addlinespace[4pt]
\multicolumn{7}{@{}l}{\textit{Cut points 0.4 and 0.8}} \\[2pt]

Left
& $+5.8^{*}$ & $+21.7^{***}$
& $-4.7$ & $-9.7$
& $-7.6$ & $+0.1$ \\

Right
& $-2.5$ & $+40.6$
& $+17.8^{*}$ & $+33.3^{*}$
& $-36.5$ & $+132.1$ \\

Centrist
& $-13.7$ & $+7.3$
& $+37.1$ & $+35.9$
& $+48.5$ & $+37.1$ \\

Unknown
& $+22.5^{***}$ & $+26.5^{***}$
& $-7.4$ & $-1.0$
& $-34.0$ & $-3.6$ \\

\bottomrule
\end{tabular}

\begin{tablenotes}[flushleft]
\small
\item \textit{Note.} Music = fans versus r/Music users; Celeb = fans versus celebrity fans. Values are percentage changes exponentiated from the regression coefficients. For cut points 0.2 and 0.7, the $+13.5$ estimate for right-leaning fans in right subreddits (vs.\ r/Music) is marginally significant ($p=0.08$). $^{*}p<0.05$, $^{**}p<0.01$, $^{***}p<0.001$.
\end{tablenotes}

\end{threeparttable}
\end{table}

\textcolor{olive}{Table~\ref{tab:ideology-classification} reports the classification performance of the ideology measure. The classification distinguishes left-leaning ($F1=0.80$) and right-leaning ($F1=0.82$) users well but performs less well on centrists ($F1=0.69$), with both lower precision and lower recall. Several factors contribute to this weaker centrist performance. First, centrist is the only class bounded on both sides by two cut points. Left- and right-leaning users are each separated from centrists by a single cut point, whereas centrists must be distinguished from both. As a result, even small, inconsistent shifts in a user’s behavior can push a centrist into an adjacent class. Second, compared with explicitly partisan communities, some centrist communities, such as r/moderatepolitics, may also attract left- and right-leaning users. Therefore, the centrist class may mixes genuine centrists with partisans from both sides. Finally, the ground-truth labels (i.e., flairs) for centrists may be conceptually less reliable. As \citeauthor{klar2016independent} \shortcite{klar2016independent} argue, many Americans who describe themselves as independent or centrist are not true moderates but partisans who decline to advertise a partisan label, often out of distaste for open partisanship. If some self-identified centrists in fact behave as partisans, then the flair-based centrist label is a noisy proxy for genuine centrism, and the misclassification reflects this.}

\textcolor{olive}{This weaker centrist classification does not threaten our main findings. Our central claims concern the directional mobilization of left- and right-leaning fans, and both groups are classified with high precision and recall, meaning these subgroups are reliably composed of the intended users. The findings for centrists are null, which we interpret cautiously, as we cannot determine whether centrists genuinely were not mobilized, or whether the weaker classification of this subgroup obscured a real effect.}

\begin{table}[H]
\centering
\caption{Classification performance of the ideology measure,
validated against user flairs.}
\label{tab:ideology-classification}
\begin{tabular}{lccc}
\toprule
Class & Precision & Recall & F1 \\
\midrule
Left-leaning  & 0.80 & 0.81 & 0.80 \\
Right-leaning & 0.83 & 0.81 & 0.82 \\
Centrist      & 0.70 & 0.69 & 0.69 \\

\bottomrule
\end{tabular}
\end{table}

\section{Ideology distribution across groups}
Table~\ref{tab:ideology_dist} reports the ideology distribution across groups. All three groups follow a similar pattern: users without known ideology form the majority, followed by left-leaning, then right-leaning, with centrists being the smallest group. Notably, r/Music has a larger proportion of ideologically identifiable users, suggesting this group is more politically engaged overall.

\begin{table}[H]
\centering
\small
\caption{Ideology distribution across groups.
         Percentages are within-group proportions.
         Users without sufficient prior activity in political
         subreddits are classified as  unknown.}
\label{tab:ideology_dist}
\setlength{\tabcolsep}{3pt}
\begin{tabular}{@{}lrrr@{}}
\toprule
 & \textbf{Swift fans} & \textbf{r/Music} & \textbf{Celeb fans} \\
\midrule
Left  & 10{,}659 (12.2\%) & 17{,}508 (20.0\%) &  9{,}191 (10.5\%) \\
Centrist      &      664  (0.8\%) &  1{,}238  (1.4\%) &      882  (1.0\%) \\
Right &      937  (1.1\%) &  1{,}812  (2.1\%) &  1{,}660  (1.9\%) \\
Unknown       & 75{,}357 (86.0\%) & 67{,}059 (76.5\%) & 75{,}884 (86.9\%) \\
\midrule
Total         & 87{,}617          & 87{,}617          & 87{,}617          \\
\bottomrule
\end{tabular}
\end{table}

\textcolor{olive}{
\section{Re-estimating ideology on a shorter window}
\label{sec:ideology-window}}
\textcolor{olive}{
Our ideology estimates are based on political activity observed over a nine-year period (2015--2024), during which users’ ideological positions may have shifted. To assess whether the estimates are sensitive to the length of this window, we re-run the correspondence analysis on comments from January 1, 2020 to September 9, 2024 and compare the resulting scores against those from the nine-year window used in the main analysis. Of the 2.64 M users classified under the original window, 30\% do not receive an estimate in the new four-year window, reflecting the reduction in available activity. The remaining 1.85 M form the basis of the comparison below.}
\textcolor{olive}{
To compare the two sets of estimates, we z-score each estimate on its own distribution so that magnitudes are directly comparable, then compute the correlation between them on users who received an estimate in both windows. Pearson and Spearman correlations are 0.96 and 0.93, respectively, indicating that the two windows produce nearly identical estimates. Applying the same cut points used in the main analysis ($<0$ = left, $>0.4$ = right), 94.86\% of users retained their original ideology label. We then re-estimate the ideology models (Equation 2) using new ideology estimates. Results remain consistent (Table~\ref{tab:author-cutpoints-20-24}). 
Overall, the results indicate that the estimated ideology remains stable when using a shorter estimation window.}

\begin{table}[H]
\centering
\caption{Post-endorsement change (\%) using ideology estimates from 2020 to 2024}
\label{tab:author-cutpoints-20-24}
\begin{threeparttable}
\small
\setlength{\tabcolsep}{1.5pt}
\renewcommand{\arraystretch}{0.95}

\begin{tabular}{@{}lcccccc@{}}
\toprule
& \multicolumn{2}{c}{Left subs}
& \multicolumn{2}{c}{Right subs}
& \multicolumn{2}{c}{Centrist subs} \\
\cmidrule(lr){2-3}
\cmidrule(lr){4-5}
\cmidrule(lr){6-7}
Fan ideo & Music & Celeb & Music & Celeb & Music & Celeb \\
\midrule

Left
& $+5.5^{*}$
& $+22.7^{***}$
& $-8.0$
& $-11.1$
& $-10.9$
& $-6.1$ \\

Right
& $-6.5$
& $+22.3$
& $+22.2^{*}$
& $+34.0^{*}$
& $-15.6$
& $+102.7^{*}$ \\

Centrist
& $+17.6$
& $+20.9$
& $+15.1$
& $-10.6$
& $+18.0$
& $+24.1$ \\

Unknown
& $+22.0^{***}$
& $+26.9^{***}$
& $-7.4$
& $+2.1$
& $-28.1$
& $-4.6$ \\

\bottomrule
\end{tabular}

\begin{tablenotes}[flushleft]
\small
\item \textit{Note.} Music = fans versus r/Music users; Celeb = fans versus celebrity fans. Values are percentage changes exponentiated from the regression coefficients. $^{*}p<0.05$, $^{**}p<0.01$, $^{***}p<0.001$.
\end{tablenotes}

\end{threeparttable}
\end{table}

\textcolor{olive}{{\section{Parallel-Trends assumption check}}
We conduct formal tests of parallel trend using only pre-endorsement observations (days $-60$ through $-1$). We estimate a separate negative-binomial model for each of the four outcomes and each control-group comparison:
}
\textcolor{olive}{
\begin{equation*}
  \log(y_{it}) = \alpha_i + \beta_1 \text{DaysRelative}_t + \beta_2 \text{fan}_i \times \text{DaysRelative}_t + \epsilon_{it}
\end{equation*}
}\textcolor{olive}{
where $y_{it}$ is the number of comments for user $i$ on pre-endorsement day $t$. We estimate the model four times, once for each outcome: (1) total political comments, (2) comments in left-leaning subreddits, (3) comments in right-leaning subreddits, and (4) comments in centrist subreddits. $\alpha_i$ denotes user fixed effects. $\text{DaysRelative}_t$ is the number of days relative to the endorsement. $\text{fan}_i$ equals 1 for Swift fans and 0 for users in the relevant control group. The coefficient $\beta_2$ captures the difference in the pre-endorsement trends between Swift fans and the relevant control group. We test the null hypothesis $H_0: \beta_2 = 0$. A statistically significant estimate would indicate differential linear pre-trends, whereas a statistically insignificant estimate means the data do not detect a difference in the two groups' linear trend before the endorsement.}
\textcolor{olive}{
Table~\ref{tab:pretrend-coefs} reports the estimated differential pre-trend
coefficients ($\beta_2$).
Every estimate is small in magnitude, and none is statistically significant. We therefore find no evidence of differential linear pre-trends for any outcome or either
control-group comparison, consistent with the visual evidence (Figure~\ref{fig:parallel-trends}). These diagnostics support the parallel-trends assumption.}
\begin{table}[H]
  \centering
  \small
  \caption{Differential linear pre-trend coefficients ($\beta_2$). Standard errors in parentheses.
           None of the estimates is statistically significant.}
  \label{tab:pretrend-coefs}
  \setlength{\tabcolsep}{3pt}
  \begin{tabular}{@{}lrrr@{}}
    \toprule
    \textbf{Outcome} & \textbf{Fans vs r/Music} & \textbf{Fans vs celeb fans} \\
    \midrule
    All political subreddits  & $-0.002$  & $0.003$  \\
                              & $(0.001)$ & $(0.002)$ \\
    Left-leaning subreddits   & $-0.002$  & $0.002$  \\
                              & $(0.001)$ & $(0.002)$ \\
    Right-leaning subreddits  & $-0.009$  & $0.001$  \\
                              & $(0.007)$ & $(0.006)$ \\
    Centrist subreddits       & $0.0001$   & $0.005$  \\
                              & $(0.007)$ & $(0.007)$ \\
    \bottomrule
  \end{tabular}
  \\[4pt]
  \footnotesize
\end{table}

\textcolor{olive}{\section{Justification for model selection }}
\textcolor{olive}{The Negative Binomial model is chosen over the simpler Poisson regression because political commenting is an overdispersed count outcome. The estimated dispersion parameter $\theta$ ranges from 0.13 to 0.21 across models (Table~\ref{tab:nb_vs_poisson}). Smaller values indicate heavier overdispersion. Under overdispersion, Poisson standard errors are
underestimated, inflating test statistics \cite{cameron2013regression}. Therefore, we choose Negative Binomial models. To further assess model fit, we re-estimate every specification as a Poisson model and compare AIC (Table~\ref{tab:nb_vs_poisson}). The Negative Binomial fits better in all models.}

\begin{table}[!h]
\caption{Model fit comparison: Negative Binomial vs.\ Poisson}
\label{tab:nb_vs_poisson}
\centering
\footnotesize
\renewcommand*{\arraystretch}{1.05}
\setlength{\tabcolsep}{3pt}
\begin{tabular}{@{}lrrrr@{}}
\toprule
Model & AIC (NB) & AIC (Pois.) & $\Delta$AIC & $\theta$ \\
\midrule
Eq. 1                & 2,568,910 & 3,524,090 & 955,180 & 0.203 \\
Eq. 2: left subs     & 2,323,286 & 3,154,378 & 831,092 & 0.201 \\
Eq. 2: right subs    &   223,616 &   304,667 &  81,051 & 0.128 \\
Eq. 2: centrist subs &   136,245 &   206,154 &  69,908 & 0.126 \\
Eq. 3                & 2,568,722 & 3,523,302 & 954,580 & 0.203 \\
Eq. 4                & 2,555,122 & 3,497,671 & 942,548 & 0.209 \\
\bottomrule
\end{tabular}

\vspace{4pt}
\begin{minipage}{\columnwidth}
\footnotesize
\textit{Note:} Eq. is an abbreviation for Equation. $\Delta$AIC $=$ AIC(Poisson) $-$ AIC(NB).
Positive values favor the Negative Binomial. $\theta$ is the estimated
dispersion parameter, where smaller values indicate greater overdispersion.
\end{minipage}
\end{table}

\textcolor{olive}{
\section{Robustness: alternative observation windows}}

\begin{figure}[H]
  \centering
  \includegraphics[width=\columnwidth]{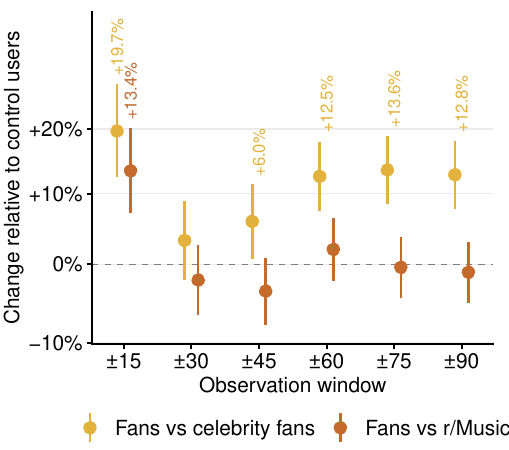}
  \caption{Post-endorsement change in political commenting across
  observation windows. Points show Swift fans' change in political
  commenting relative to control users with 95\% CIs, estimated from
  Equation~\ref{eq:1} on windows of $\pm$15 to $\pm$90 days around the
  endorsement. Values are obtained by exponentiating the regression
  coefficients. The orange color represents the comparison between Swift
  fans and r/Music control users. The yellow color represents the
  comparison between Swift fans and celebrity fan control users.}
  \label{fig:window}
\end{figure}

\textcolor{olive}{Our main analysis uses a 121-day observation window. To assess whether our results depend on this choice, we re-estimate Equation~\ref{eq:1} across six
observation windows: 15, 30, 45, 60, 75, and 90 days before and after the endorsement. Figure~\ref{fig:window} shows the estimated mobilization effect relative to each control group in each window, with 95\% confidence intervals.}

\textcolor{olive}{The results show that the immediate effect ($\pm$15 days) is largest and does not depend on the control group. In the narrowest window ($\pm$15 days), Swift fans increased
political commenting relative to both control groups: by 13.4\% relative to
r/Music control users ($\beta = 0.126$, $SE = 0.029$, $p < 0.001$) and by
19.7\% relative to celebrity fan control users ($\beta = 0.179$, $SE = 0.032$,
$p < 0.001$). The control-group sensitivity reported in the main analysis is
therefore not present in this window. When the observation window is restricted
to the period in which the endorsement was most salient, the fan group
increased political engagement relative to both control groups.}

\textcolor{olive}{In the $\pm$30 day window, the estimates relative to both control groups fall close to zero and are no longer significant. This decline indicates that the increased engagement observed in the first 15 days was not sustained.}

\textcolor{olive}{Beginning with the $\pm$45 day window, the mobilization effect appears again.
The estimate (in comparison with celebrity fan control users) is $+6.0\%$ at $\pm$45 days and $+12.5\%$ at
$\pm$60 days, and it remains at a similar level at $\pm$75 days ($+13.6\%$) and
$\pm$90 days ($+12.8\%$). The fan--r/Music estimate remains near zero across
all of these windows.}

\textcolor{olive}{These estimates suggest that the mobilization effect did not persist at a constant level: it surged immediately after the endorsement, then declined, and then rose again as the time approached Election Day (November 5, 2024, 56 days after the endorsement). One interpretation is that the endorsement did not only elicit a short burst of political engagement, but also left fans in a more politically activated state, and that this activation became consequential again when the election made political participation salient and timely. Because we match on political involvement, fans and control users had comparable baseline levels of political activity, and absent the endorsement we would expect them to respond to the election similarly. The divergence is therefore unlikely to reflect pre-existing differences in political involvement between the groups. Under this interpretation, the endorsement's effect was not confined to the days immediately following it. Instead, it left fans more readily mobilized when a later political event made participation salient.}

\textcolor{olive}{
\section{Robustness: directional mobilization measured by upvoted comments}}
\textcolor{olive}{An increase in commenting within a given political subreddit does not show that the user's comments align with that community's ideological position. A user could become more active in a subreddit while expressing disagreement with its prevailing view. To test this possibility, we re-estimate the ideology models (Equation 2) using comments that received a score above 1 as the dependent variable. On Reddit, a score above 1 indicates that the comment received net upvotes from the community. Because subreddits tend to upvote content consistent with their position, this measure captures commenting that aligns with community ideology.}

\textcolor{olive}{The results replicate the directional pattern reported in the main analysis (Table~\ref{tab:upvoted-ideology}). In left-leaning subreddits, left-leaning Swift fans and Swift fans without known ideology significantly increased their upvoted commenting relative to control users of the same ideology. In right-leaning subreddits, right-leaning Swift fans significantly increased their upvoted commenting relative to control users of the same ideology. Centrist Swift fans again showed no significant change in any subreddit type. In other words, fans did not simply become more active in these communities. They contributed comments that the communities upvoted, indicating alignment with the community's ideological position and confirming that mobilization followed fans' pre-existing ideologies.}
\begin{table}[H]
\centering
\small
\caption{Post-endorsement change (\%) in upvoted commenting (score $>1$) by
fan ideology and subreddit ideology, relative to control users of the same
ideology.}
\label{tab:upvoted-ideology}
\begin{threeparttable}
\setlength{\tabcolsep}{4pt}
\begin{tabular}{@{}lcccccc@{}}
\toprule
& \multicolumn{2}{c}{Left subs} & \multicolumn{2}{c}{Right subs} & \multicolumn{2}{c}{Centrist subs} \\
\cmidrule(lr){2-3}\cmidrule(lr){4-5}\cmidrule(lr){6-7}
Fan ideo & Music & Celeb & Music & Celeb & Music & Celeb \\
\midrule
Left  & $+4.7$ & $+15.6^{***}$ & $-13.0$ & $-29.6$ & $-16.3$ & $-14.5$ \\
Right & $-11.5$ & $+8.3$ & $+27.9^{*}$ & $+32.1^{*}$ & $+9.1$ & $+57.9$ \\
Centrist      & $+10.4$ & $-13.0$ & $+9.7$ & $-6.3$ & $+17.2$ & $+13.1$ \\
Unknown       & $+23.9^{***}$ & $+14.7^{*}$ & $-10.1$ & $-11.6$ & $-33.6$ & $-17.9$ \\
\bottomrule
\end{tabular}
\begin{tablenotes}[flushleft]
\small
\item \textit{Note.} Music = fans versus r/Music users; Celeb = fans versus celebrity fans. Values are percentage changes exponentiated from the regression coefficients. The $+4.7$ estimate for left-leaning fans in left
subreddits (vs.\ r/Music) is marginally significant ($p=0.06$).
$^{*}p<0.05$, $^{**}p<0.01$, $^{***}p<0.001$.
\end{tablenotes}
\end{threeparttable}
\end{table}

\section{Regression Tables}
\noindent
\newsavebox{\mainresultstable}
\savebox{\mainresultstable}{%
   \footnotesize
   \renewcommand*{\arraystretch}{0.9}
   \begin{tabular*}{\linewidth}{@{\extracolsep{\fill}}lccc}
      \toprule
                             & Equation 1     & Equation 3     & Equation 4     \\
                             
      \midrule
      post                   & 0.049$^{**}$   & -0.116$^{***}$ & 0.995$^{***}$  \\
                             & (0.017)        & (0.030)        & (0.034)        \\
      music $\times$ post    & -0.020         & 0.146$^{***}$  & -0.103$^{*}$   \\
                             & (0.021)        & (0.040)        & (0.041)        \\
      celeb $\times$ post    & -0.118$^{***}$ & 0.025          & -0.082         \\
                             & (0.024)        & (0.042)        & (0.045)        \\
      faninv $\times$ post   &                & 0.081$^{***}$  &                \\
                             &                & (0.013)        &                \\
      faninv $\times$ post $\times$ music
                             &                & -0.081$^{***}$ &                \\
                             &                & (0.017)        &                \\
      faninv $\times$ post $\times$ celeb
                             &                & -0.068$^{***}$ &                \\
                             &                & (0.019)        &                \\
      polinv $\times$ post   &                &                & -0.296$^{***}$ \\
                             &                &                & (0.010)        \\
      polinv $\times$ post $\times$ music
                             &                &                & -0.008         \\
                             &                &                & (0.013)        \\
      polinv $\times$ post $\times$ celeb
                             &                &                & -0.026         \\
                             &                &                & (0.014)        \\
      \\
      Observations           & 4,701,939      & 4,701,939      & 4,701,939      \\
      \\
      Squared Correlation    & 0.24170        & 0.24093        & 0.17797        \\
      \\
      AIC                    & 2,568,909.9    & 2,568,722.4    & 2,555,122.4    \\
      \\
      Author FE              & Included            & Included            & Included            \\
      \bottomrule
   \end{tabular*}%
}%
\begin{minipage}{\wd\mainresultstable}
   \captionof{table}{\label{tab:main_results} DiD models of political commenting}

   \usebox{\mainresultstable}

   \smallskip
   \footnotesize
   \textit{Note:} Standard errors in parentheses.
   $^{*}$ $p<0.05$, $^{**}$ $p<0.01$, $^{***}$ $p<0.001$.
   All models include author fixed effects with standard errors clustered at the author level.
\end{minipage}

\clearpage
\begin{center}
   \newsavebox{\didtable}
   \savebox{\didtable}{%
      \renewcommand*{\arraystretch}{0.9}
      \begin{tabular}{lccc}
         \toprule
                                 & Left subs      & Right subs     & Center subs \\   
                                 
         \midrule 
         post                    & 0.086          & -0.611$^{***}$ & 0.070\\   
                                 & (0.091)        & (0.161)        & (0.194)\\   
         post × left-leaning     & -0.190$^{*}$   & 0.215          & -0.124\\   
                                 & (0.093)        & (0.195)        & (0.214)\\   
         post × right-leaning    & 0.129          & 0.410$^{*}$    & 0.255\\   
                                 & (0.166)        & (0.187)        & (0.296)\\   
         post × unknown ideology & 0.843$^{***}$  & 1.34$^{***}$   & 1.08$^{***}$\\   
                                 & (0.102)        & (0.219)        & (0.300)\\   
         post × centrist × music & -0.118         & -0.088         & -0.142\\   
                                 & (0.116)        & (0.211)        & (0.232)\\   
         post × left × music     & -0.054$^{*}$   & 0.094          & 0.162\\   
                                 & (0.025)        & (0.144)        & (0.130)\\   
         post × right × music    & 0.092          & -0.207         & -0.0004\\   
                                 & (0.167)        & (0.121)        & (0.301)\\   
         post × unknown × music  & -0.202$^{***}$ & 0.079          & 0.420\\   
                                 & (0.056)        & (0.185)        & (0.294)\\   
         post × centrist × celeb & -0.087         & 0.046          & -0.151\\   
                                 & (0.121)        & (0.230)        & (0.252)\\   
         post × left × celeb     & -0.208$^{***}$ & 0.137          & 0.054\\   
                                 & (0.028)        & (0.151)        & (0.143)\\   
         post × right × celeb    & -0.208         & -0.284$^{*}$   & -0.540\\   
                                 & (0.161)        & (0.120)        & (0.295)\\   
         post × unknown × celeb  & -0.237$^{***}$ & 0.014          & 0.066\\   
                                 & (0.059)        & (0.182)        & (0.315)\\   
          \\
         Observations            & 4,438,643      & 593,868        & 274,186\\  
         \\
         Squared Correlation     & 0.23166        & 0.17684        & 0.17542\\ 
         \\
         AIC                     & 2,323,285.8    & 223,615.6      & 136,245.4\\  
          \\
         Author FE               & Included            & Included            & Included\\  
         \bottomrule
      \end{tabular}%
   }%
   \begin{minipage}{\wd\didtable}
      \captionof{table}{\label{tab:ideology_results} DiD models of political commenting in left, right, and centrist political subreddits (Equation 2)}

      \usebox{\didtable}

      \smallskip
      \footnotesize
      \textit{Note:} Standard errors in parentheses.
      $^{*}$ $p<0.05$, $^{**}$ $p<0.01$, $^{***}$ $p<0.001$.
      All models include author fixed effects with standard errors clustered at the author level. Observation counts differ because the Negative Binomial fixed-effects estimator drops users who have no variation in the outcome (i.e., zero comments across the observation window).
   \end{minipage}
\end{center}

\end{document}